%% file: main.tex
\documentclass[journal]{IEEEtran}

\ifdefined\pdfsuppresswarningpagegroup
\fi

\usepackage[T1]{fontenc}
\usepackage{amsmath,amssymb}
\usepackage{graphicx}
\usepackage[caption=false,font=footnotesize]{subfig}
\usepackage{booktabs}
\usepackage{multirow}
\usepackage{array}
\usepackage{cite}
\usepackage{placeins}
\usepackage[hidelinks]{hyperref}
\usepackage{xcolor}
\usepackage{pgfplots}
\pgfplotsset{compat=1.18}
\definecolor{bbblue}{HTML}{0B0099}
\definecolor{bbred}{HTML}{C70000}

\hypersetup{
  pdftitle={Weather-Dependent Wavelength--Protocol Selection for Satellite Quantum Key Distribution},
  pdfauthor={Abigail Whelan, Kahei Wong, and Adetunmise C. Dada},
  pdfsubject={Weather-conditioned wavelength and protocol selection for satellite quantum key distribution},
  pdfkeywords={quantum key distribution, satellite communications, entanglement distribution, atmospheric attenuation, wavelength selection}
}

\graphicspath{{Figures/}}

\newcommand{\etaD}{\eta_{\mathrm D}}

\begin{document}
\raggedbottom

\title{Weather-Dependent Wavelength--Protocol Selection for Satellite Quantum Key Distribution}

\author{Abigail~Whelan, Kahei~Wong, and Adetunmise~C.~Dada\thanks{A. Whelan, K. Wong, and A. C. Dada are with the School of Physics and Astronomy, University of Glasgow, Glasgow G12 8QQ, United Kingdom.}\thanks{Corresponding author: A. C. Dada (e-mail: \href{mailto:adetunmise.dada@glasgow.ac.uk}{\nolinkurl{adetunmise.dada@glasgow.ac.uk}}).}}

\maketitle

\begin{abstract}
Satellite quantum key distribution (QKD) offers a route towards global-scale quantum-secure communication, yet link availability and performance depend strongly on wavelength-dependent atmospheric loss. Here, we investigate joint wavelength and protocol selection using MODTRAN atmospheric simulations and wavelength-resolved models of BB84, BBM92 and E91. We compare finite-key BB84 and BBM92 for the same 500-km satellite pass and receiver model, with E91 providing a CHSH-based diagnostic of entanglement quality. At 785~nm, clear-sky secret keys are 16.2 million bit/pass for BB84 and 14.7 million bit/pass for BBM92. Both protocols remain viable across the telecom window to 1.63~micrometres, yielding 6.23 million and 5.78 million bit/pass at 1550~nm. The same wavelength ordering persists under 0.5-km cirrus, whereas dense fog and low liquid-water cloud cause both protocols to abort. Atmospheric screening identifies transmission windows around 10--12~micrometres that do not yield a finite key under the nominal aperture, detector, thermal-background and finite-block assumptions. These windows identify opportunities for purpose-designed long-wave apertures, improved detectors and stronger background rejection. The resulting weather-dependent operating map supports selection of viable wavelength--protocol pairs while retaining entanglement-based options for mission trust policies and future satellite-QKD hardware.
\end{abstract}


\section{Introduction}
\IEEEPARstart{S}{atellite} quantum key distribution (QKD) is moving from proof-of-principle demonstrations toward operational quantum-network infrastructure. Satellite-to-ground QKD, satellite entanglement distribution, entanglement-based secure cryptography over 1120~km, and real-time key delivery from a microsatellite have established the physical basis for wide-area service~\cite{liao2017satellite,yin2017distribution,yin2020entanglement,li2025microsatellite}. The engineering question is consequently changing from whether such a link can operate to which link, wavelength, and protocol should be selected during a finite satellite pass.

Atmospheric loss is spectrally structured and changes with molecular absorption, aerosols, fog microphysics, and cloud optical depth~\cite{bourgoin2013leo,vasylyev2017weather,liorni2019weather,giggenbach2022atmosphere}. Most satellite-QKD studies evaluate a fixed, technologically mature wavelength, commonly near 800 or 1550~nm. Recent work has examined wavelength and terminal-design choices within decoy-state BB84, site-dependent link budgets, and weather-aware ground-station diversity~\cite{hearne2025wavelength,behera2024linkbudget,anipeddi2025diversity}. These studies establish wavelength and site diversity as important design variables. Entanglement-based wavelength selection and protocol switching remain unresolved, including whether an entanglement-based link remains feasible as weather, source brightness, and detector efficiency change.

Prepare-and-measure and entanglement-based protocols respond differently to loss, background, source brightness, detector efficiency, and finite sample size. BB84 is the most mature option for satellite deployment~\cite{bennett1984bb84,sidhu2022finite}; E91 uses Bell correlations to bound an adversary's information~\cite{ekert1991e91,pironio2009device}; and BBM92 uses entanglement with two measurement bases~\cite{bennett1992bbm92}. A recent composable treatment of finite-block BBM92 establishes a practical route to entanglement-based satellite-pass key lengths~\cite{sidhu2026operational}. Protocol choice also changes the network trust boundary. Conventional prepare-and-measure satellite QKD establishes separate keys between the spacecraft and each ground station, with inter-ground-station delivery then using the spacecraft as a trusted relay, as demonstrated by Micius~\cite{liao2018relay}. A dual-downlink entanglement architecture can distribute the two photons to separate ground stations and permit the source and satellite to remain untrusted, provided the ground receivers are trusted and the associated security assumptions are satisfied~\cite{yin2020entanglement}. BBM92 does not thereby become device-independent, since its measurement devices remain trusted. This architectural distinction gives BBM92 an operational role even when BB84 offers the larger secret-key throughput: a mission that excludes the spacecraft from its trust boundary may prefer entanglement distribution. Prior protocol comparisons generally hold wavelength or channel conditions fixed, whereas wavelength studies generally hold the protocol fixed. Here, we treat wavelength and protocol as coupled adaptation variables under explicit weather states.

Two-photon interference and near-maximal entanglement have been demonstrated at 2.1~$\mu$m~\cite{prabhakar2020two,dada2021near}; a two-colour 3.37/1.555-$\mu$m entanglement source has enabled laboratory hybrid-channel QKD~\cite{li2025twocolour}; and recent simulations show that time-bin QKD near 4~$\mu$m can outperform near-infrared links under adverse weather if the receiver is sufficiently efficient~\cite{delazzari2026midinfrared}. Broadband short-wave-infrared wavefront control is also progressing~\cite{he2026metalens}. These developments motivate a quantitative separation between atmospheric transmission windows and end-to-end finite-key operating points.

The central advance of this work is a weather-conditioned operating map in which wavelength and QKD protocol are coupled control variables. We first use a broad atmospheric and entanglement-parameter sweep to identify candidate regions. We then evaluate decoy-state BB84 and BBM92 in finite secret bit/pass using the same pass and hardware model. This two-stage construction exposes protocol-dependent feasible regions, identifies the transmission windows that yield a positive finite key for the terminal considered and informs the choice of operating conditions: retain the link, switch band or protocol, hand over to another ground station, postpone transmission, or declare a no-link state.

\section{Channel and Protocol Models}
\label{sec:model}

\subsection{Weather-conditioned atmospheric channel}
We write the end-to-end channel efficiency $\eta_{\mathrm{ch}}$ as
\begin{equation}
 \eta_{\mathrm{ch}}(\lambda,t,w)=\eta_{\mathrm{geo}}(t)\,
 \eta_{\mathrm{atm}}(\lambda,w)\,\eta_{\mathrm{sys}}(\lambda),
 \label{eq:channel}
\end{equation}
where $\lambda$ is the optical wavelength, $t$ is the time relative to closest approach and $w$ denotes the weather state. Here, $\eta_{\mathrm{geo}}$ is the geometric coupling efficiency along the pass, $\eta_{\mathrm{atm}}$ is the atmospheric transmittance and $\eta_{\mathrm{sys}}$ is the system efficiency, which accounts for diffraction, terminal transmission and detector response in the matched model. We obtain $\eta_{\mathrm{atm}}$ from MODTRAN6 and express the corresponding atmospheric loss $L_{\mathrm{atm}}$ in decibels as
\begin{equation}
 L_{\mathrm{atm}}(\lambda,w)=-10\log_{10}\eta_{\mathrm{atm}}(\lambda,w)\quad[\mathrm{dB}].
 \label{eq:loss}
\end{equation}
The simulations use rural aerosols, a nominal 500-km satellite-to-ground path, and otherwise common radiative-transfer settings~\cite{berk2014modtran6}. Advective and radiative fog are swept from 0.1 to 0.9~km visibility. Cloud cases comprise altostratus, cirrus, cirrus-thin, cumulus, nimbostratus, stratocumulus, and stratus at thicknesses of 0.2 and 0.5~km, and these controlled profiles focus on spectral effects. The different droplet distributions of advective and radiative fog produce markedly different extinction spectra~\cite{alnaboulsi2004fog,duthon2019fog,gultepe2007fog}.

\subsection{Finite-key decoy-state BB84}
For BB84, the MODTRAN loss is added to the pass-dependent geometric and system losses and supplied to SatQuMA, which numerically optimises basis bias, signal and decoy probabilities, and intensities~\cite{sidhu2021satquma}. A positive secure key length (SKL) is the composable key remaining after error correction and privacy amplification. A zero output is classified as unavailable. This finite-block criterion is essential for the limited contact time of a satellite pass~\cite{lim2021smallblock,sidhu2022finite}.

\begin{table*}[t]
\caption{Atmospheric Screening and Matched Finite-Key Models}
\label{tab:settings}
\centering
\footnotesize
\begin{tabular}{@{}p{2.6cm}p{6.7cm}p{7.2cm}@{}}
\toprule
Parameter & Broad screening calculation & Matched finite-key calculation \\
\midrule
Purpose & Locate atmospheric and entanglement feasible regions & Compare protocols in finite secret bit/pass \\
Wavelength & 0.2--20~$\mu$m continuous sweep & 0.785, 0.850, 1.550, 1.630, 2.100, 4.000, 4.670, 10.600~$\mu$m \\
Pass & 500-km atmospheric path/profile & 500~km; elevation $\geq10^{\circ}$ \\
Source clock & BB84: 1~GHz; entanglement results normalised per pulse & 200~MHz for BB84 and BBM92 \\
Security output & BB84 finite SKL; E91/BBM92 asymptotic fraction & Composable BB84 and BBM92 finite SKL \\
Receiver model & Atmospheric/background screening & 70-cm aperture, 10-nm filter, $5\times10^{-8}$-sr FOV \\
\bottomrule
\end{tabular}
\end{table*}

The broad BB84 sweep isolates atmospheric wavelength selection, so wavelength-dependent source and detector response are omitted from $\eta_{\mathrm{sys}}$ at this stage. The primary extraneous-count probability is $10^{-8}$ per pulse. For the additional daylight simulations, we use the background measured near 784.5~nm as a spectral reference~\cite{basset2023daylight}. These results provide an atmospheric upper envelope. The matched calculation below tests candidate wavelengths with diffraction, detector response, thermal radiance, field of view, timing gates and finite block size.

\subsection{Entanglement parameter-space model for E91 and BBM92}
We describe the photon pair by the Bell state $\lvert\Phi^{+}\rangle$ and its density matrix $\rho_{\Phi}$,
\begin{equation}
 \lvert\Phi^{+}\rangle=\frac{\lvert00\rangle+\lvert11\rangle}{\sqrt{2}},\qquad
 \rho_{\Phi}=\lvert\Phi^{+}\rangle\!\langle\Phi^{+}\rvert,
 \label{eq:bellstate}
\end{equation}
where $\lvert 0\rangle$ and $\lvert 1\rangle$ are orthogonal single-photon basis states and the two entries in $\lvert 00\rangle$ and $\lvert 11\rangle$ refer to the two arms. We represent uncorrelated accidental events by the maximally mixed state $\rho_{\mathrm{mix}}=I_4/4$, where $I_4$ is the four-dimensional identity operator. Let $\mu$ be the mean number of photon pairs generated per pulse. For arm $i=1,2$, $\eta_i$ is the overall detection efficiency and $d_i$ is the probability of an accidental count per pulse. The coincidence-to-accidental ratio (CAR) is~\cite{harada2009car}
\begin{equation}
 \mathrm{CAR}=1+\frac{\mu\eta_1\eta_2}
 {\left(\mu\eta_1+d_1\right)\left(\mu\eta_2+d_2\right)}.
 \label{eq:car}
\end{equation}
The density matrix $\rho'$ of the detected two-photon state, including accidental coincidences, is
\begin{equation}
 \rho'=\left(1-\frac{1}{\mathrm{CAR}}\right)\rho_{\Phi}
       +\frac{1}{\mathrm{CAR}}\rho_{\mathrm{mix}}.
 \label{eq:imperfect}
\end{equation}
The arm efficiencies include the weather-dependent MODTRAN transmittance and the detector efficiency $\etaD$. At each wavelength, the accidental probabilities are obtained by scaling a daylight-background measurement at 784.5~nm by the corresponding solar spectral irradiance. This calculation isolates the spectral dependence of solar background. Section~\ref{sec:outlook} describes the next steps towards a complete detector-background model.

For E91, we use $\rho'$ to calculate the Clauser--Horne--Shimony--Holt (CHSH) parameter $S$ at the standard measurement settings and the quantum bit error rate (QBER) $Q$ for measurements in the same basis. The asymptotic secure fraction $r_{\mathrm{E91}}$ is bounded by~\cite{pironio2009device}
\begin{equation}
 r_{\mathrm{E91}}\geq 1-h_2(Q)-h_2\!\left(
 \frac{1+\sqrt{(S/2)^2-1}}{2}\right),
 \label{eq:e91}
\end{equation}
where $h_2(p)=-p\log_2p-(1-p)\log_2(1-p)$ is the binary entropy in bits for an event of probability $p$. For BBM92, the $Z$ and $X$ bases contribute $R_Z$ and $R_X$, respectively, to the asymptotic secure fraction $r_{\mathrm{BBM92}}$:
\begin{align}
 R_Z&\geq q_Z\left[1-f_{\mathrm e}h_2(E_Z)-h_2(E_X)\right],\\
 R_X&\geq q_X\left[1-f_{\mathrm e}h_2(E_X)-h_2(E_Z)\right],\\
 r_{\mathrm{BBM92}}&\geq R_Z+R_X,
 \label{eq:bbm92}
\end{align}
where $q_Z$ and $q_X$ are the fractions of sifted rounds in the $Z$ and $X$ bases, $E_Z$ and $E_X$ are the corresponding QBERs and $f_{\mathrm e}$ is the error-correction inefficiency. For the numerical sweep, $q_X=q_Z=1/2$ and $f_{\mathrm e}=1$. This ideal-reconciliation setting makes the BBM92 values optimistic and prevents direct numerical comparison with the finite-key BB84 SKL.

\subsection{Comparison of key lengths and secure fractions}
BB84 reports finite secure bits per pass; E91 and BBM92 report normalised asymptotic lower-bound fractions over $(\lambda,\mu,\etaD)$. We therefore compare (i) whether a positive region exists, (ii) its wavelength span, and (iii) its sensitivity to $\mu$ and $\etaD$. For E91, we evaluate the bound in Eq.~\eqref{eq:e91} using the calculated CHSH parameter and QBER. A device-independent implementation would require a loophole-free Bell test.

\subsection{Matched finite-key comparison}
The protocol-ranking calculation uses a single satellite-to-ground downlink for both protocols. In BBM92, an entangled-pair source is located at the satellite terminal; one photon is measured locally with efficiency $\eta_A=0.25$ (for example) and the second is transmitted to the optical ground station with efficiency $\eta_B(t,\lambda,w)$. This configuration places one atmospheric and diffractive channel in each protocol and gives a direct link-level comparison. We also evaluate a symmetric dual-downlink benchmark in which the source remains on the satellite and both photons are transmitted to ground receivers through identical, simultaneous pass profiles. Each arm then contains the wavelength-dependent atmospheric, diffraction, terminal, detector and receiver-background contributions. The symmetric construction isolates the penalty from the second optical channel; separated ground stations can be represented by substituting their two site-specific time-dependent profiles. The number $m$ of sifted BBM92 coincidences accumulated over a pass is
\begin{equation}
 m=\frac{f_s}{2}\sum_t D_t,
 \label{eq:bbmblock}
\end{equation}
where $f_s=200$~MHz is the pair-source repetition rate and $D_t$ is the coincidence probability per emitted pair in the one-second interval indexed by $t$. The factor $1/2$ is the probability that both receivers choose the same basis. The probability $D_t$ includes true coincidences, signal--extraneous coincidences in either arm, double-extraneous coincidences and afterpulsing~\cite{sidhu2026operational}. The accompanying error block includes those accidental events, the afterpulse contribution and a 1\% intrinsic polarisation error. Dark counts are $5\times10^{-7}$ per gate and the afterpulse probability is $10^{-3}$.

We assign a fraction $\beta$ of the sifted block to parameter estimation, giving $k=\lfloor\beta m\rfloor$ test rounds and $n=m-k$ raw key bits. Following the random-sampling-without-replacement analysis of Ref.~\cite{sidhu2026operational}, the final secret key length $\ell$ in bits satisfies
\begin{align}
 \ell \leq {}& \log_2\!\left[4\left(10^{-s}-2^{-t}-2\epsilon_{\mathrm{pe}}\right)^2\right]
 +n\left[1-h_2(\delta+\nu)\right] \nonumber\\
 &-1.19n h_2(\delta)-t,
 \label{eq:bbmfinite}
\end{align}
where $\delta$ is the sifted QBER and $\nu$ is the statistical margin used to bound the phase error rate by $\delta+\nu$. The parameter-estimation error term $\epsilon_{\mathrm{pe}}$ is evaluated using an auxiliary sampling deviation $\xi$, with $0<\xi<\nu<1/2-\delta$. The factor $1.19$ accounts for the inefficiency of error correction. We set the security target to $10^{-s}$ with $s=9$. In Eq.~\eqref{eq:bbmfinite} alone, $t=\log_2 10^{s+2}$ denotes the verification overhead in bits, with $2^{-t}$ the corresponding bound on the probability of accepting unequal keys. We optimise Eq.~\eqref{eq:bbmfinite} over $(\beta,\nu,\xi)$ with $0<\beta\leq1/2$ and abort if no admissible positive integer $\ell$ exists. The decoy-state BB84 calculation uses the corresponding $10^{-9}$ secrecy level and the SatQuMA Chernoff-bound finite-key equations. We implemented the BB84 calculation in Mathematica and validated it against a SatQuMA reference case. The relative difference was 0.197\%.

The common terminal has 9.31-dB zenith diffraction loss at 785~nm, scaled as $\lambda^{-2}$ for a fixed transmitter aperture, together with 9~dB of wavelength-independent terminal loss excluding the detector. The receiver diameter is 70~cm. The detector-efficiency envelope at $\{0.785,0.850,1.550,1.630,2.100,4.000,4.670,10.600\}$~$\mu$m is $\{0.50,0.50,0.60,0.55,0.02,10^{-3},7.32\times10^{-4},10^{-5}\}$. Receiver background is evaluated with a 290-K Planck-radiance stress test, the MODTRAN atmospheric emissivity, a 10-nm filter and a $5\times10^{-8}$-sr field of view. The BB84 gate is 1~ns and the BBM92 coincidence window is 5~ns. These assumptions are held fixed across weather states and candidate wavelengths.

\section{Atmospheric Screening and BB84 Results}
\label{sec:bb84results}

\subsection{Clear sky and fog}
\begin{figure*}[!tp]
\centering
\subfloat[Clear sky.]{\includegraphics[width=0.325\textwidth]{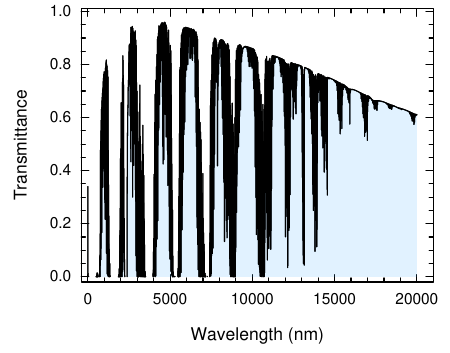}}\hfill
\subfloat[Advective fog, 0.2-km visibility.]{\includegraphics[width=0.325\textwidth]{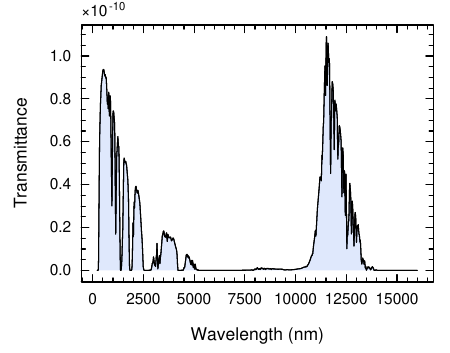}}\hfill
\subfloat[Radiative fog, 0.2-km visibility.]{\includegraphics[width=0.325\textwidth]{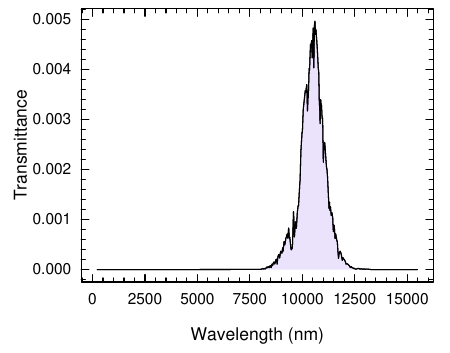}}
\caption{MODTRAN atmospheric transmittance. The weather class changes both the magnitude and position of the surviving wavelength windows.}
\label{fig:transmission}
\end{figure*}

Figure~\ref{fig:transmission} shows the clear-sky reference and representative dense fog. Clear sky retains multiple molecular windows, including a maximum simulated transmittance of 0.959 near 4.67~$\mu$m and a broad region above 0.5 from approximately 9.9 to 11.7~$\mu$m. Advective fog is substantially more attenuating than radiative fog at the same nominal visibility. At 0.775~km, the simulated peak transmittance is approximately $1.7\times10^{-3}$ near 0.867~$\mu$m for advective fog, compared with 0.19 near 10.2~$\mu$m for radiative fog. The choice of wavelength therefore depends on both the visibility and the type of fog.

\begin{figure*}[!tp]
\centering
\subfloat[Advective fog: SKL at 0.775~km.]{\includegraphics[width=0.325\textwidth]{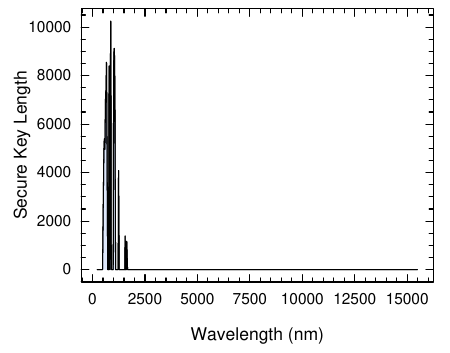}}\hfill
\subfloat[Radiative fog: SKL at 0.2~km.]{\includegraphics[width=0.325\textwidth]{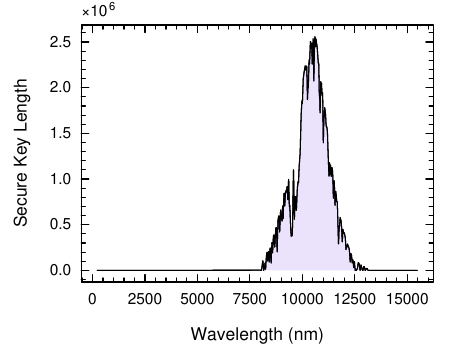}}\hfill
\subfloat[Radiative fog: QBER at 0.2~km.]{\includegraphics[width=0.325\textwidth]{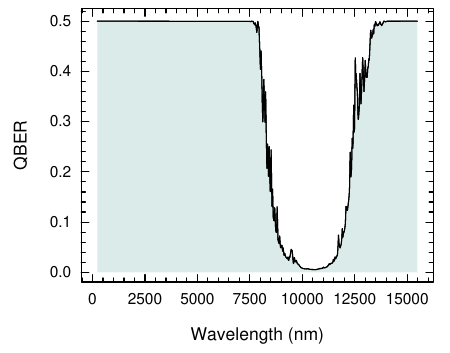}}
\caption{Finite-key BB84 in fog. Advective fog supports only a narrow solution near its upper visibility limit; radiative fog preserves a mid-infrared window at much lower visibility.}
\label{fig:fogbb84}
\end{figure*}

Figure~\ref{fig:fogbb84} carries those losses into finite-key BB84. Advective fog yields no positive key below approximately 0.775-km visibility. At that boundary, the maximum is about $1.02\times10^4$~bit/pass near 867~nm; a much smaller long-wave solution emerges by 0.8~km. At 0.2-km visibility, radiative fog supports a positive key with a peak near 10.6~$\mu$m. The coincident QBER minimum over 8--13~$\mu$m confirms the window across two protocol metrics.

\subsection{Clouds}
Low and middle liquid-water clouds generally collapse the channel; cirrus is the principal exception. Table~\ref{tab:cloudsummary} reports maxima from the wavelength sweep. Altostratus, cumulus, and nimbostratus yield no positive BB84 key at 0.2 or 0.5~km. Thin stratus and stratocumulus retain narrow windows near 11.08~$\mu$m. Cirrus and cirrus-thin instead give their global maxima near 1.62--1.63~$\mu$m and retain secondary 8--13-$\mu$m opportunities. The 10--12-$\mu$m region is therefore favourable only for particular cloud classes.

\begin{table*}[t]
\caption{Finite-Key BB84 Maxima from the Cloud Sweep}
\label{tab:cloudsummary}
\centering
\footnotesize
\begin{tabular}{@{}llrrrr@{}}
\toprule
Cloud & Thickness & Global maximum SKL & $\lambda_{\max}$ & Maximum, 0.7--1.7~$\mu$m & Maximum, 8--13~$\mu$m \\
 & (km) & (bit/pass) & ($\mu$m) & (bit/pass) & (bit/pass) \\
\midrule
Altostratus & 0.2 / 0.5 & 0 & -- & 0 & 0 \\
Cumulus & 0.2 / 0.5 & 0 & -- & 0 & 0 \\
Nimbostratus & 0.2 / 0.5 & 0 & -- & 0 & 0 \\
\midrule
Stratus & 0.2 & $1.42\times10^{7}$ & 11.089 & $1.01\times10^{5}$ & $1.42\times10^{7}$ \\
Stratus & 0.5 & 0 & -- & 0 & 0 \\
Stratocumulus & 0.2 & $3.05\times10^{8}$ & 11.079 & $6.82\times10^{6}$ & $3.05\times10^{8}$ \\
Stratocumulus & 0.5 & $6.21\times10^{5}$ & 11.077 & 0 & $6.21\times10^{5}$ \\
\midrule
Cirrus & 0.2 & $2.34\times10^{10}$ & 1.629 & $2.34\times10^{10}$ & $1.99\times10^{10}$ \\
Cirrus & 0.5 & $2.27\times10^{10}$ & 1.631 & $2.27\times10^{10}$ & $1.93\times10^{10}$ \\
Cirrus-thin & 0.2 & $2.34\times10^{10}$ & 1.631 & $2.34\times10^{10}$ & $1.99\times10^{10}$ \\
Cirrus-thin & 0.5 & $2.26\times10^{10}$ & 1.622 & $2.26\times10^{10}$ & $1.93\times10^{10}$ \\
\bottomrule
\end{tabular}
\end{table*}

\begin{figure*}[!tp]
\centering
\begin{minipage}{0.66\textwidth}
\centering
\subfloat[Stratocumulus, 0.2~km.]{\includegraphics[width=0.49\linewidth]{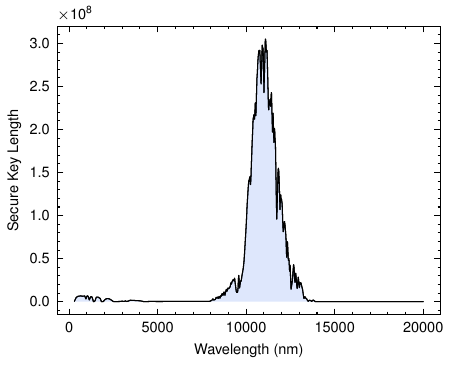}}\hspace{0.01\linewidth}
\subfloat[Stratocumulus, 0.5~km.]{\includegraphics[width=0.49\linewidth]{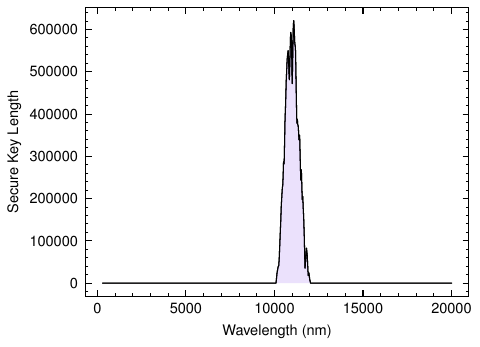}}\par\vspace{0.1em}
\subfloat[Stratus, 0.2~km.]{\includegraphics[width=0.49\linewidth]{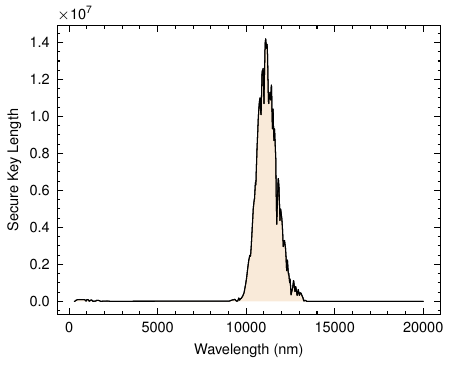}}\hspace{0.01\linewidth}
\subfloat[Cirrus, 0.5~km.]{\includegraphics[width=0.49\linewidth]{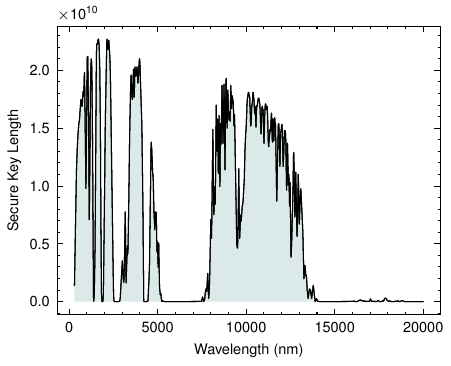}}
\end{minipage}
\caption{Representative finite-key BB84 cloud results. Liquid-water clouds retain at most a narrow long-wave solution, while cirrus preserves broad shorter- and longer-wavelength opportunities.}
\label{fig:cloudbb84}
\end{figure*}

\section{Entanglement-Based Results}
\label{sec:entresults}

\subsection{Baseline and clear-sky feasibility}
\begin{figure*}[!tp]
\centering
\subfloat[E91 baseline.]{\includegraphics[width=0.315\textwidth]{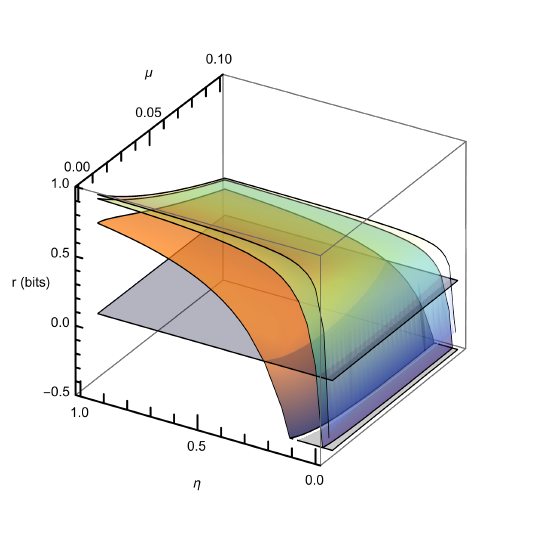}}\hspace{0.005\textwidth}\subfloat[BBM92 baseline.]{\includegraphics[width=0.315\textwidth]{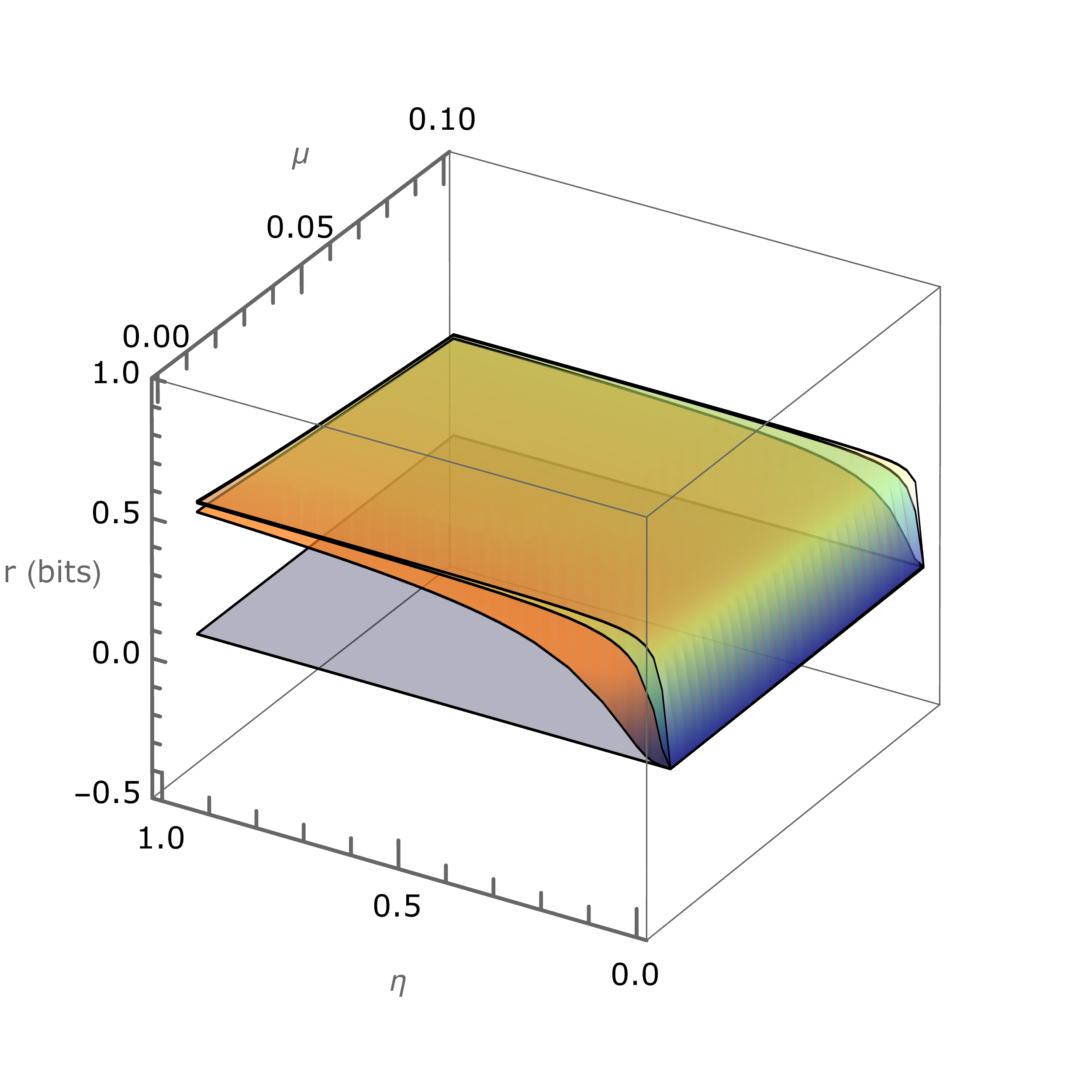}}\hspace{0.005\textwidth}\subfloat[E91 clear-sky $r=0$ contours.]{\includegraphics[width=0.35\textwidth]{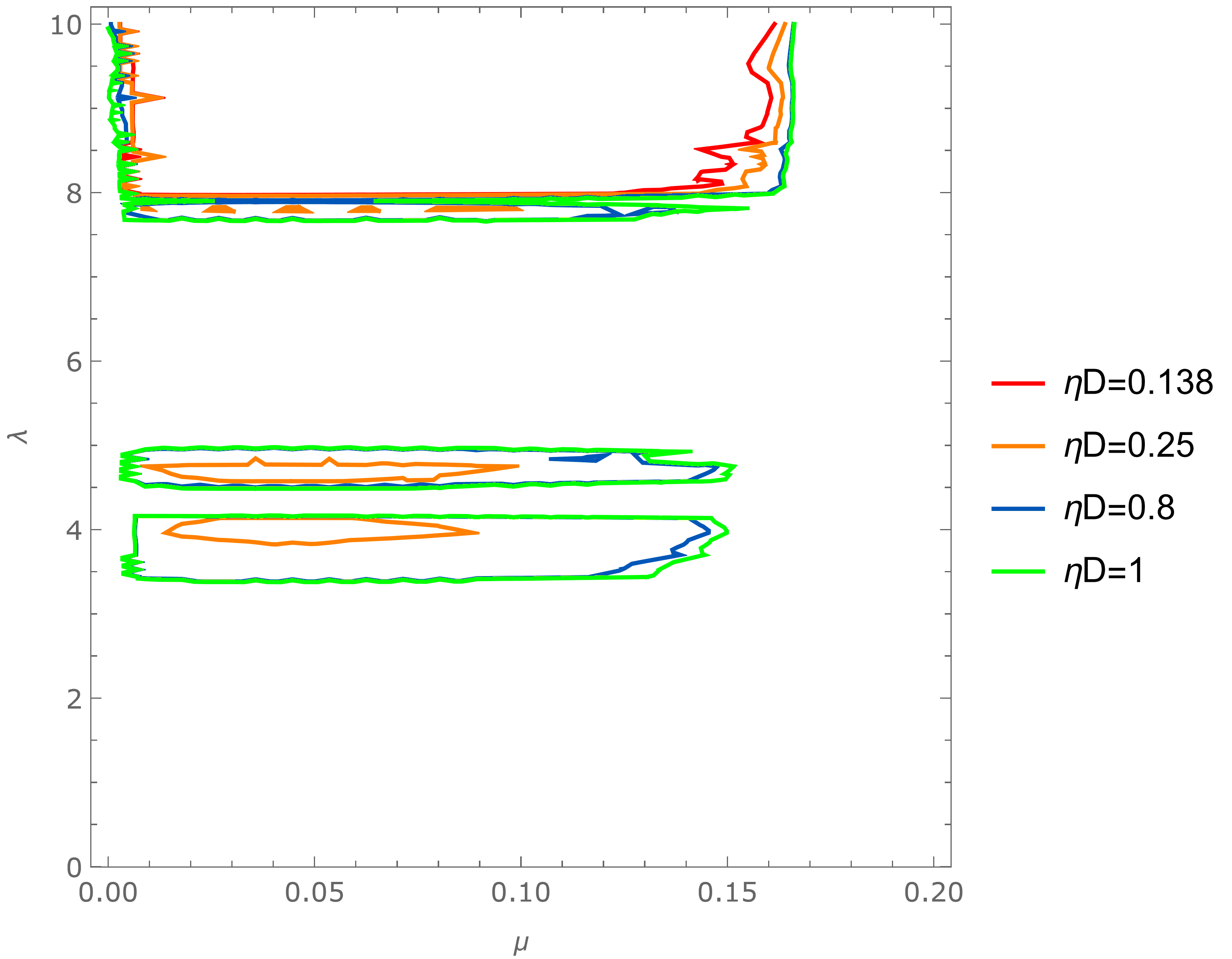}}
\caption{Entanglement-based performance under reference and clear-sky conditions. (a),(b) Lower-bound secure-fraction surfaces versus source brightness and channel efficiency at 784.75, 1550, and 2100~nm. (c) Clear-sky E91 feasibility boundary versus wavelength and source brightness for four detector efficiencies.}
\label{fig:entbaseline}
\end{figure*}

Figure~\ref{fig:entbaseline} compares the E91 and BBM92 lower-bound secure fractions. E91 can produce a larger peak lower bound but crosses below zero over much of the $(\mu,\eta)$ plane, whereas BBM92 remains positive over a broader region with ideal reconciliation. Under clear sky at 10~$\mu$m, the E91 peaks are 0.8665, 0.9184, 0.9698, and 0.9751 for $\etaD=0.138,0.25,0.8,$ and 1, respectively. The corresponding BBM92 peaks are 0.4760, 0.4854, 0.4947, and 0.4956.

The clear-sky E91 boundary in Fig.~\ref{fig:entbaseline}(c) is strongly nonlinear. Representative zero crossings include $(\mu,\lambda)\approx(0.096,7.964~\mu\mathrm m)$ at $\etaD=0.138$ and $(0.1292,7.92~\mu\mathrm m)$ for the high-efficiency case, with additional islands around 4--5~$\mu$m. Across the simulated 0.2--10-$\mu$m range, we find that a positive E91 secure fraction typically requires $\mu\lesssim0.17$. BBM92 is positive over the wider simulated $(\mu,\lambda)$ domain, although values close to zero may be operationally insignificant.

\subsection{Advective fog}
At 0.9-km advective-fog visibility, E91 never reaches a positive lower bound, even for $\etaD=1$; only a sub-threshold rise above approximately 8~$\mu$m survives. BBM92 crosses zero in the same long-wave region and reaches peaks of 0.0953 and 0.1190 for $\etaD=0.8$ and 1. In this channel, the choice of protocol determines whether the asymptotic lower bound is positive, keeping in mind that a small positive asymptotic fraction will not necessarily result in a finite satellite-pass key.

\begin{figure*}[!tp]
\centering
\begin{minipage}{0.61\textwidth}
\centering
\subfloat[E91, $\etaD=0.8$.]{\includegraphics[width=0.49\linewidth]{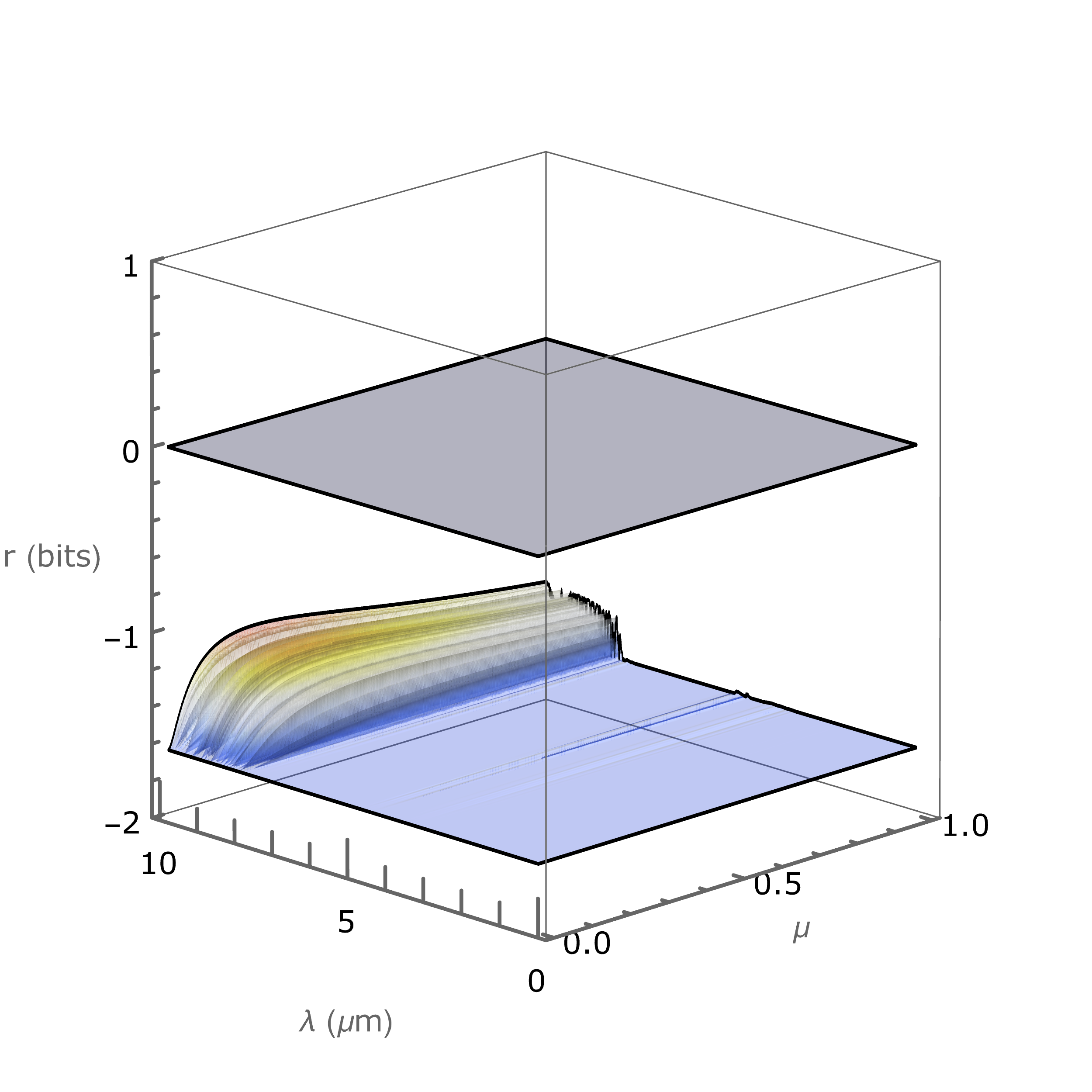}}\hspace{0.01\linewidth}
\subfloat[E91, $\etaD=1$.]{\includegraphics[width=0.49\linewidth]{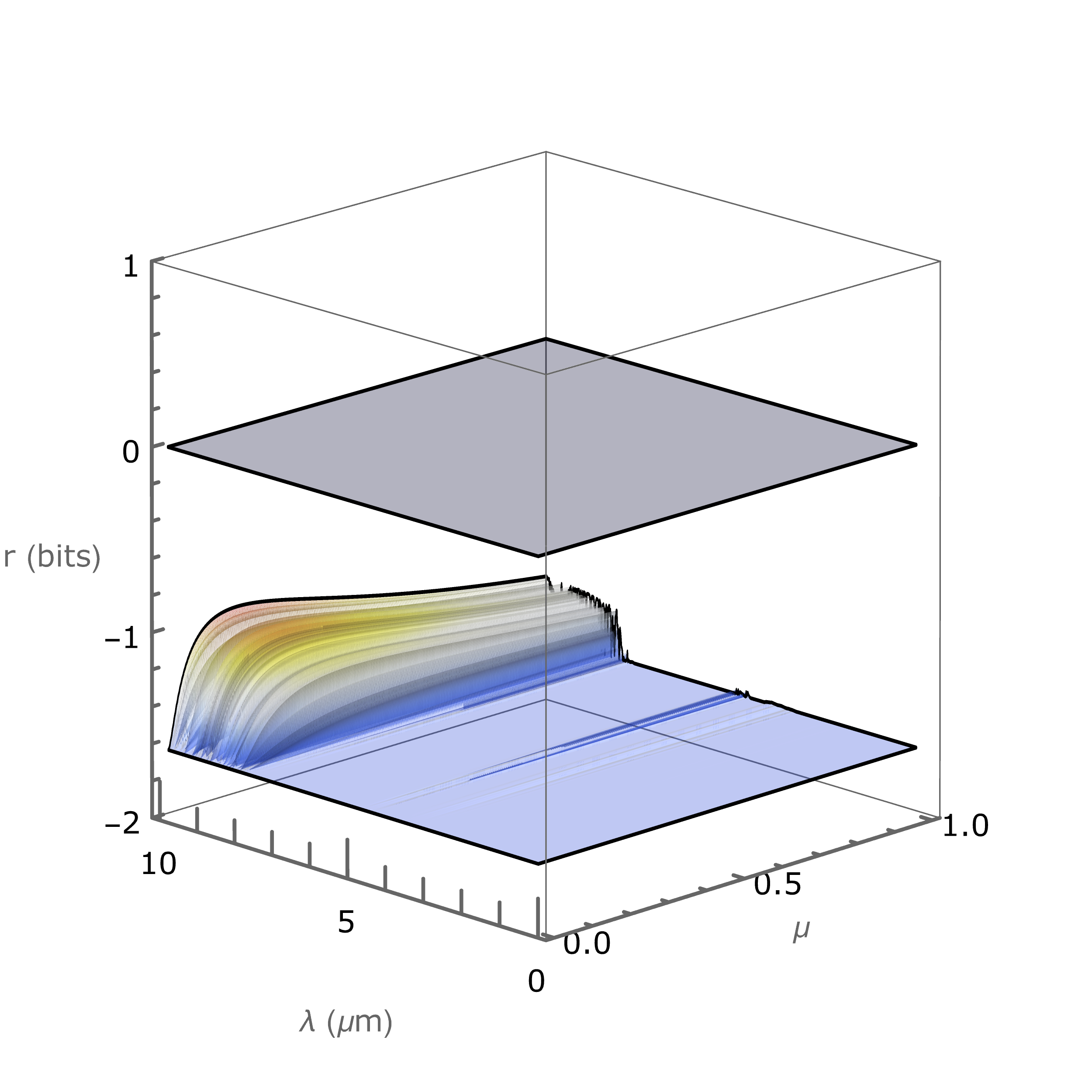}}\par\vspace{0.1em}
\subfloat[BBM92, $\etaD=0.8$.]{\includegraphics[width=0.49\linewidth]{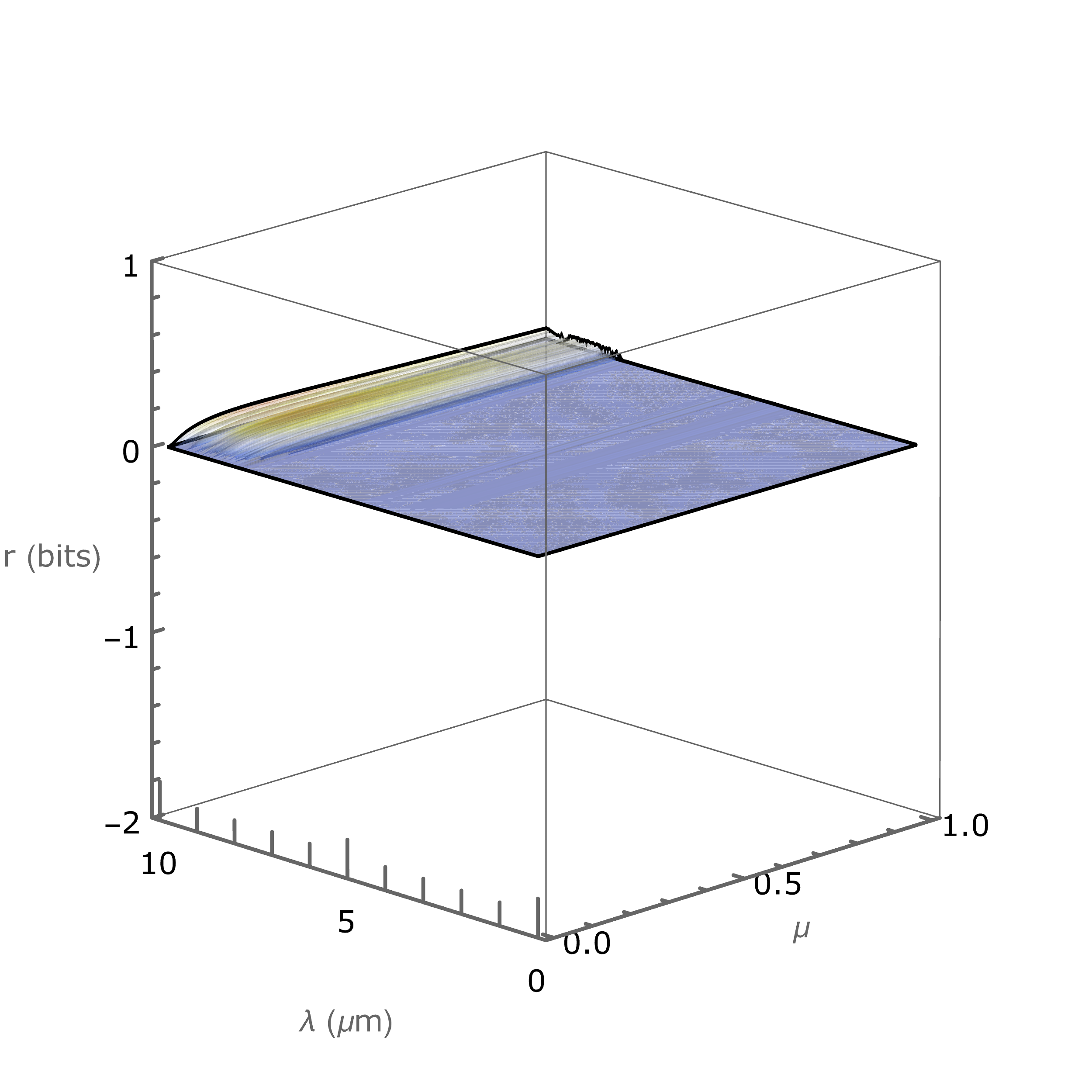}}\hspace{0.01\linewidth}
\subfloat[BBM92, $\etaD=1$.]{\includegraphics[width=0.49\linewidth]{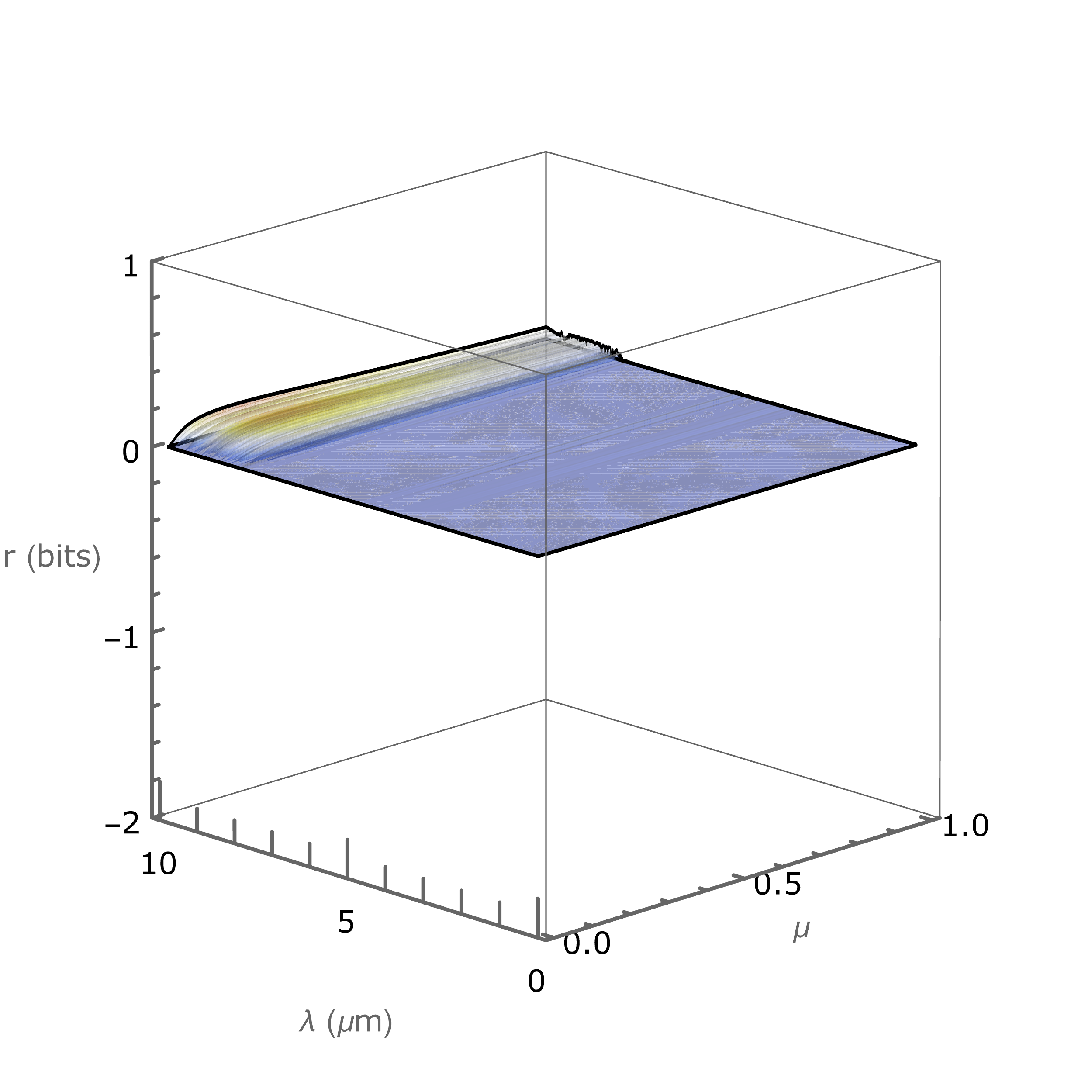}}
\end{minipage}
\caption{E91 and BBM92 lower-bound secure-fraction surfaces for 0.9-km advective-fog visibility. E91 remains below zero; BBM92 retains a small positive long-wave region.}
\label{fig:entadvfog}
\end{figure*}

\subsection{Radiative fog}
\begin{figure*}[!tp]
\centering
\subfloat[E91 threshold, $\etaD=0.02233$.]{\includegraphics[width=0.326\textwidth]{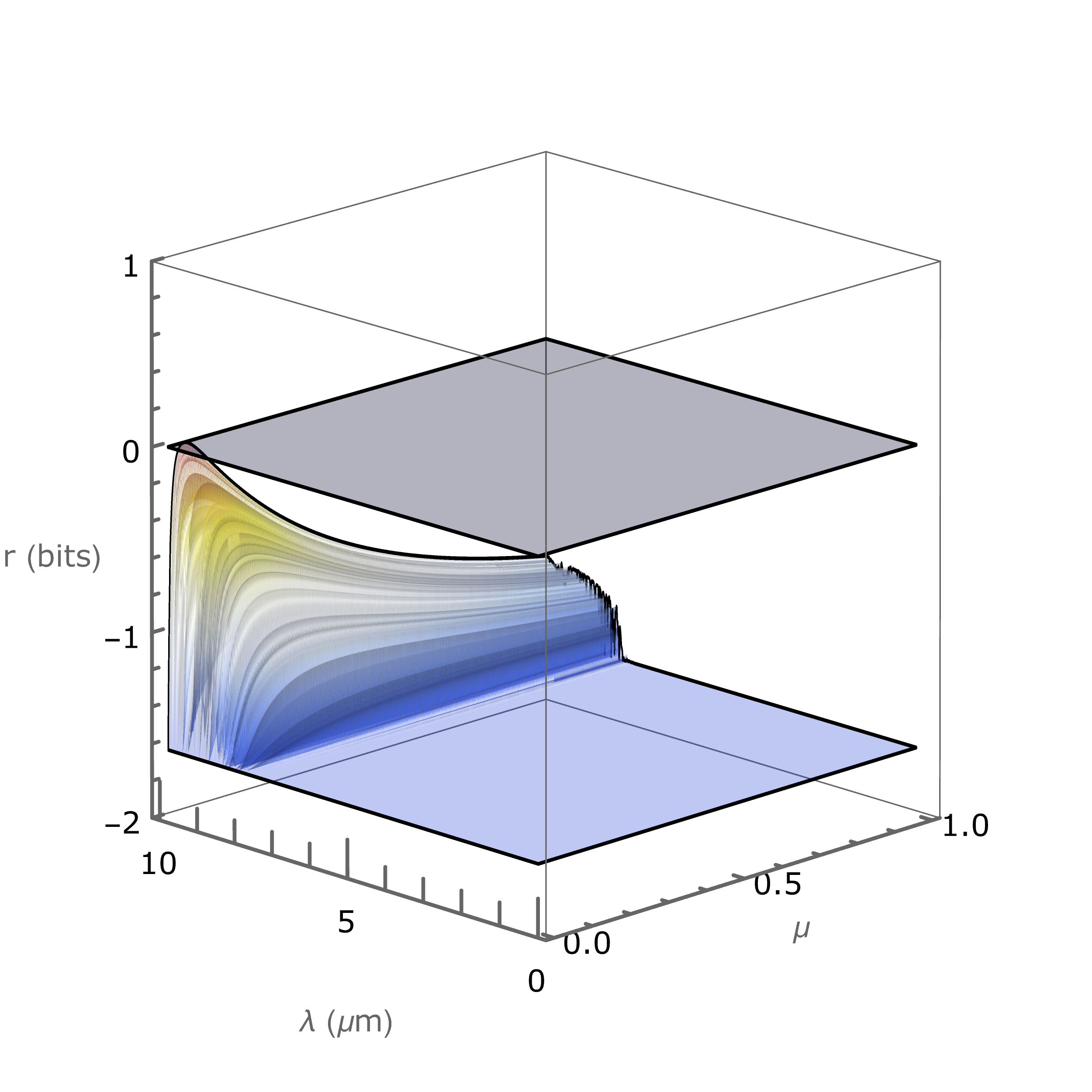}}\hspace{0.005\textwidth}
\subfloat[BBM92, $\etaD=0.25$.]{\includegraphics[width=0.326\textwidth]{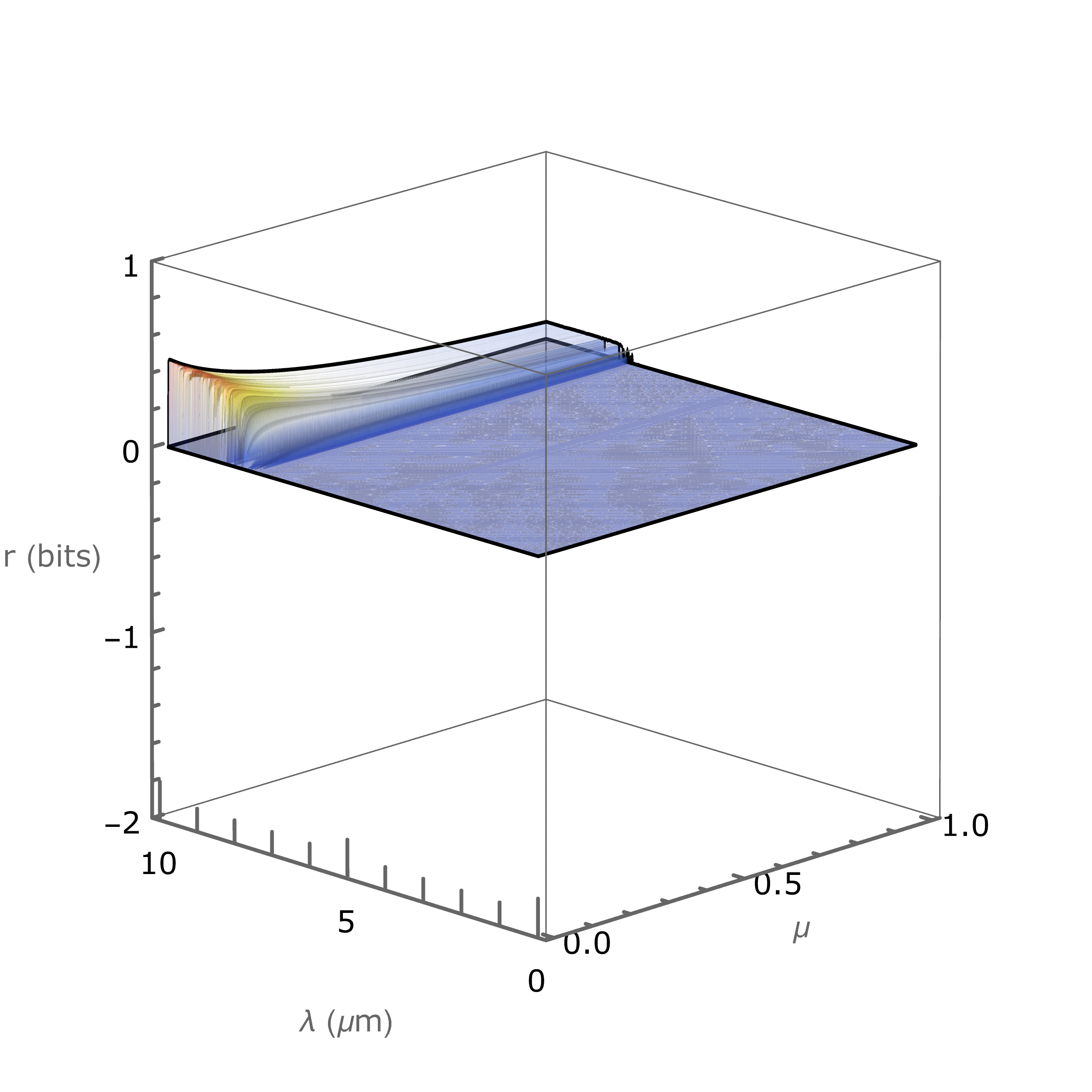}}\hspace{0.005\textwidth}
\subfloat[BBM92, $\etaD=1$.]{\includegraphics[width=0.326\textwidth]{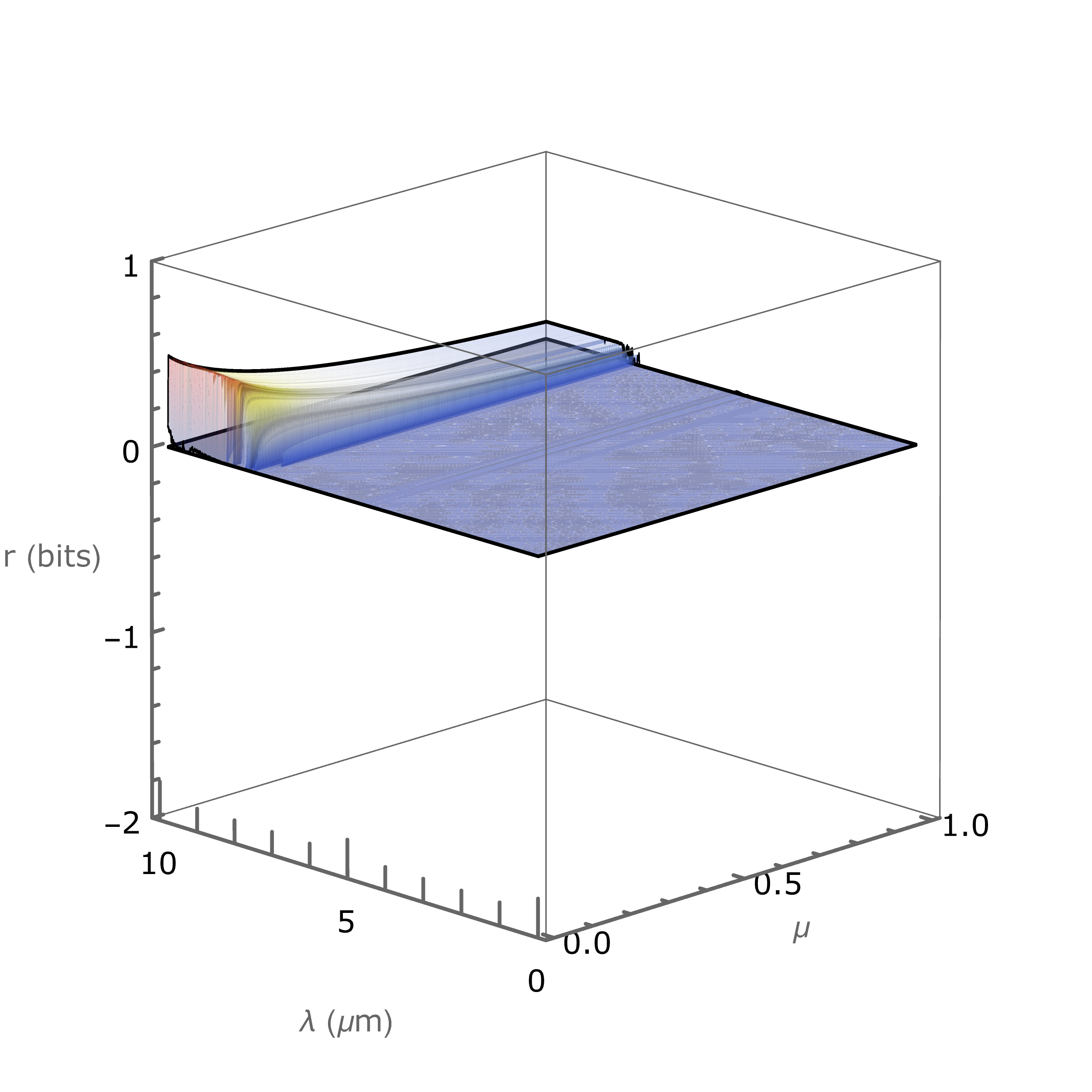}}
\caption{Radiative-fog protocol surfaces. (a) E91 at the lowest detector efficiency for which we obtain a positive lower bound. (b),(c) BBM92 at low and unit detector efficiency; its positive region spans a wider source-brightness range than E91 for the same channel and background model.}
\label{fig:radfogprotocols}
\end{figure*}

Radiative fog is markedly more favourable. E91 has positive long-wave regions for $\etaD=0.1,0.25,0.8,$ and 1. At $\etaD=0.8$, the zero-crossing boundary is approximately $\mu=0.13$ and $\lambda=8~\mu$m; at $\etaD=1$, it is $\mu=0.1292$ and $\lambda=7.96~\mu$m. The smallest detector efficiency for which the sweep contains any positive point is $\etaD=0.02233$, shown in Fig.~\ref{fig:radfogprotocols}(a). This threshold is specific to the assumed source, background, and channel model, not a general detector specification.

\begin{figure*}[!tp]
\centering
\begin{minipage}{0.61\textwidth}
\centering
\subfloat[$\etaD=0.1$.]{\includegraphics[width=0.49\linewidth]{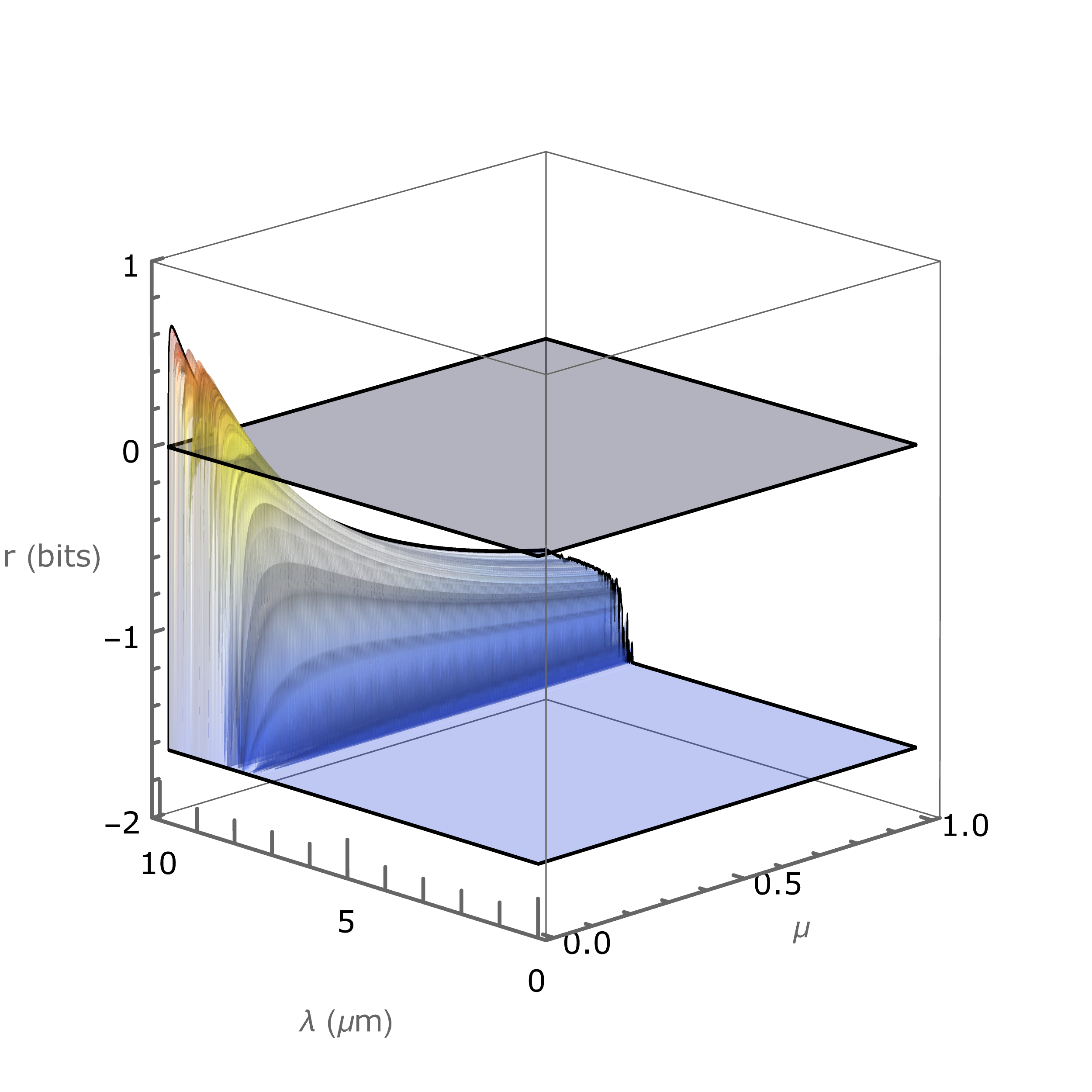}}\hspace{0.01\linewidth}
\subfloat[$\etaD=0.25$.]{\includegraphics[width=0.49\linewidth]{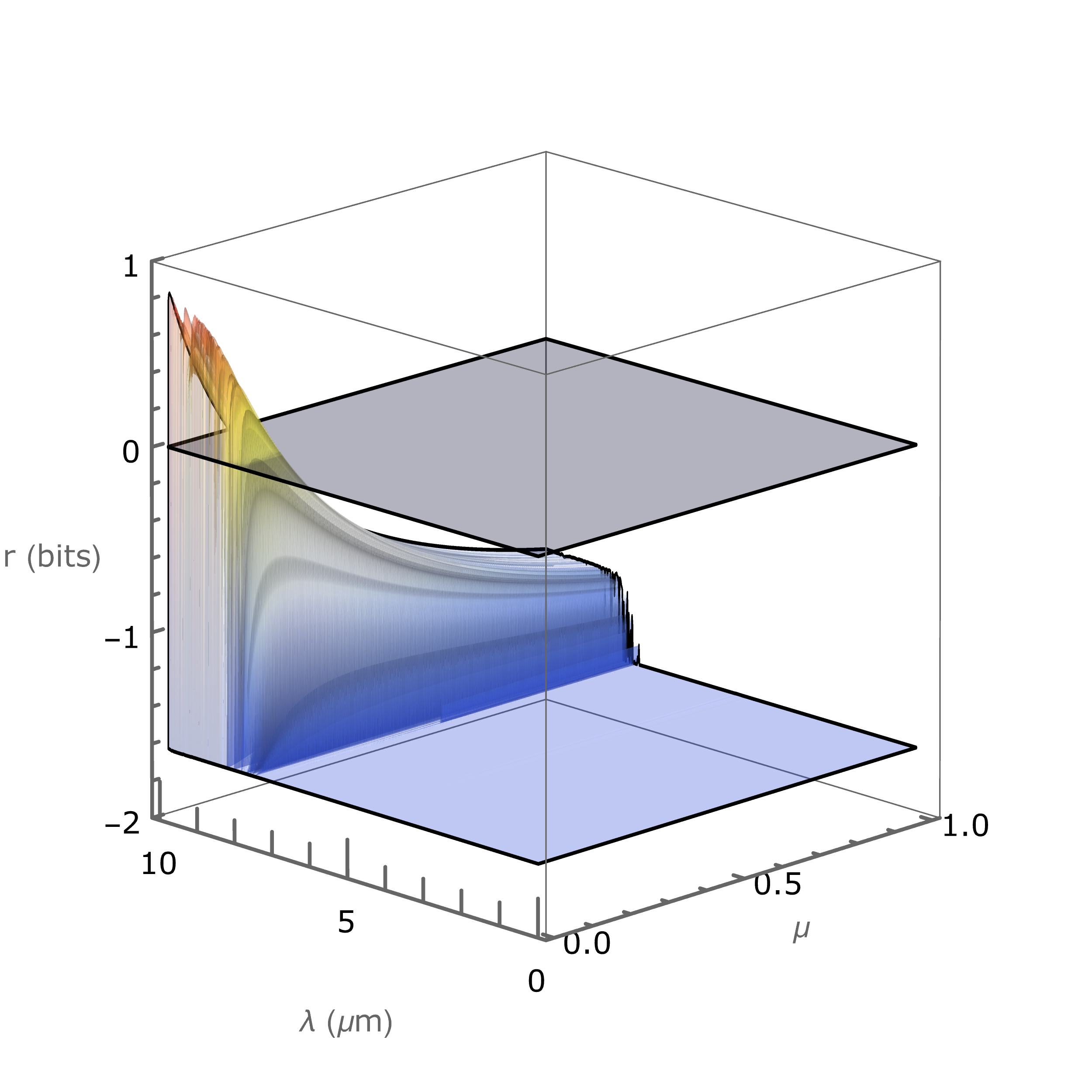}}\par\vspace{0.1em}
\subfloat[$\etaD=0.8$.]{\includegraphics[width=0.49\linewidth]{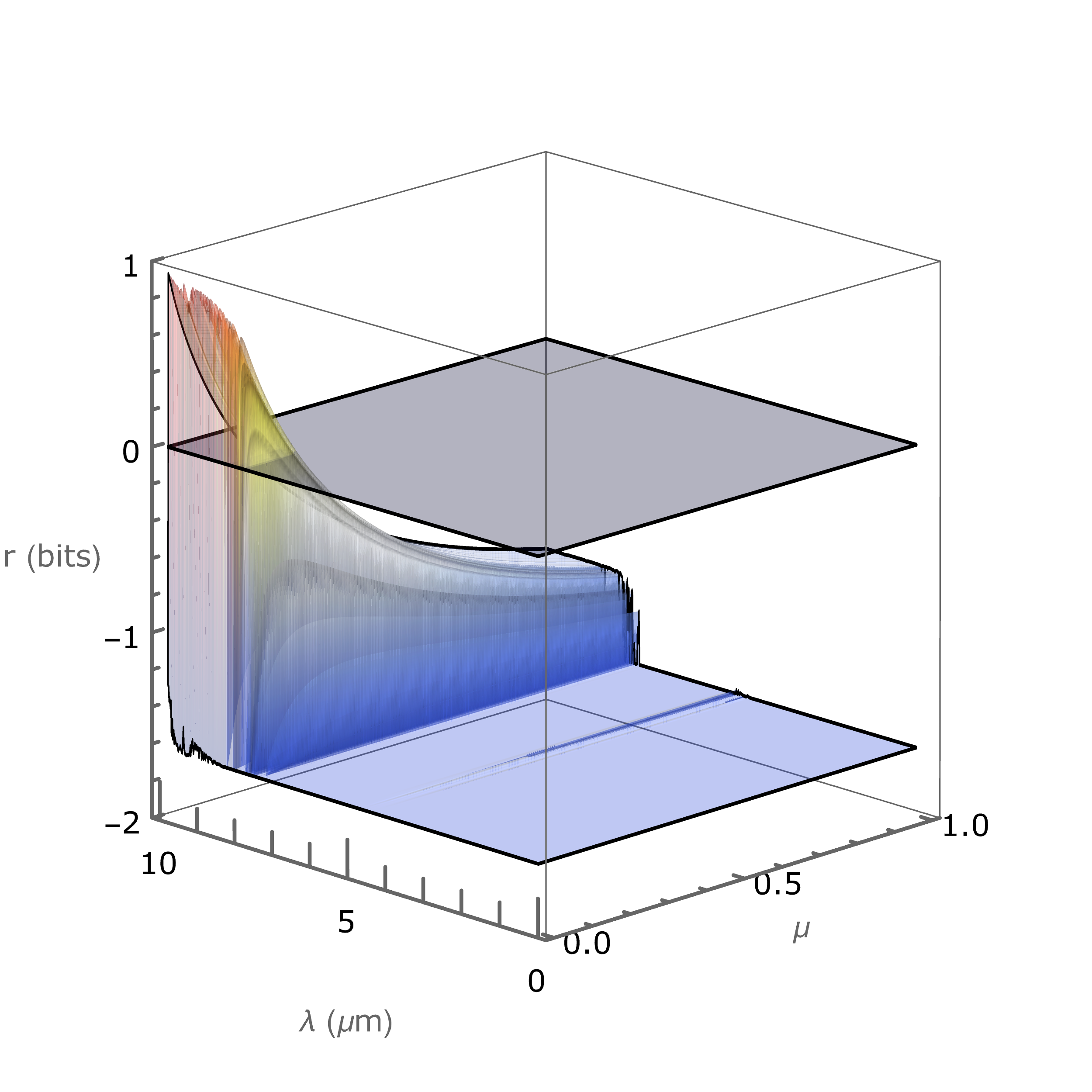}}\hspace{0.01\linewidth}
\subfloat[$\etaD=1$.]{\includegraphics[width=0.49\linewidth]{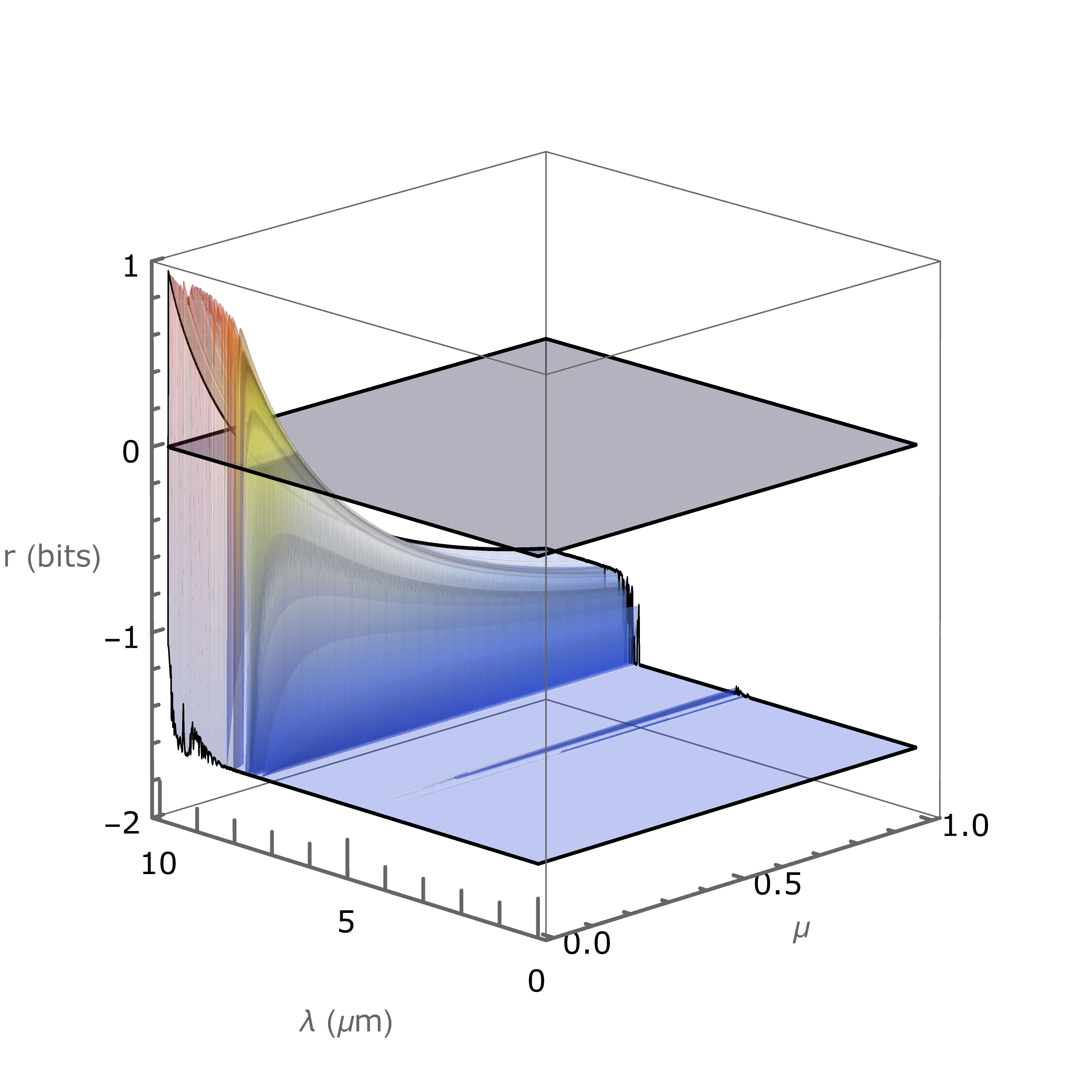}}
\end{minipage}
\caption{E91 surfaces for 0.9-km radiative-fog visibility. Positive regions emerge near the long-wave atmospheric window and expand nonlinearly with detector efficiency.}
\label{fig:e91radfog}
\end{figure*}

BBM92 remains positive over a broader $\mu$ range and is less sensitive to detector efficiency. Its peaks are 0.4310, 0.4666, 0.4874, and 0.4896 for $\etaD=0.1,0.25,0.8,$ and 1. Figure~\ref{fig:radfogprotocols}(b),(c) shows the low- and high-efficiency cases. The broad positive plateau explains the greater tolerance of BBM92 to variations in source brightness and detector efficiency, even though E91 can reach the larger peak fraction in favourable windows.

\subsection{Cirrus and stratocumulus}
Cirrus at 0.5~km resembles the clear-sky spectrum. E91 has positive islands near 4, 5, and 8--10~$\mu$m, which sharpen as $\etaD$ increases; BBM92 retains a broader positive surface with its strongest long-wave feature near 10~$\mu$m. The difference between the two protocols is particularly apparent for 0.2-km stratocumulus. E91 remains negative even at unit detector efficiency, with a peak near $-0.05$ around 10~$\mu$m. BBM92 produces positive peaks of 0.1193, 0.2671, and 0.2946 at $\etaD=0.25,0.8,$ and 1. Thus, the entanglement-based result agrees with the atmospheric map on the preferred long-wave region but disagrees on protocol feasibility.

\begin{figure*}[!tp]
\centering
\begin{minipage}{0.61\textwidth}
\centering
\subfloat[E91, cirrus 0.5~km, $\etaD=1$.]{\includegraphics[width=0.49\linewidth]{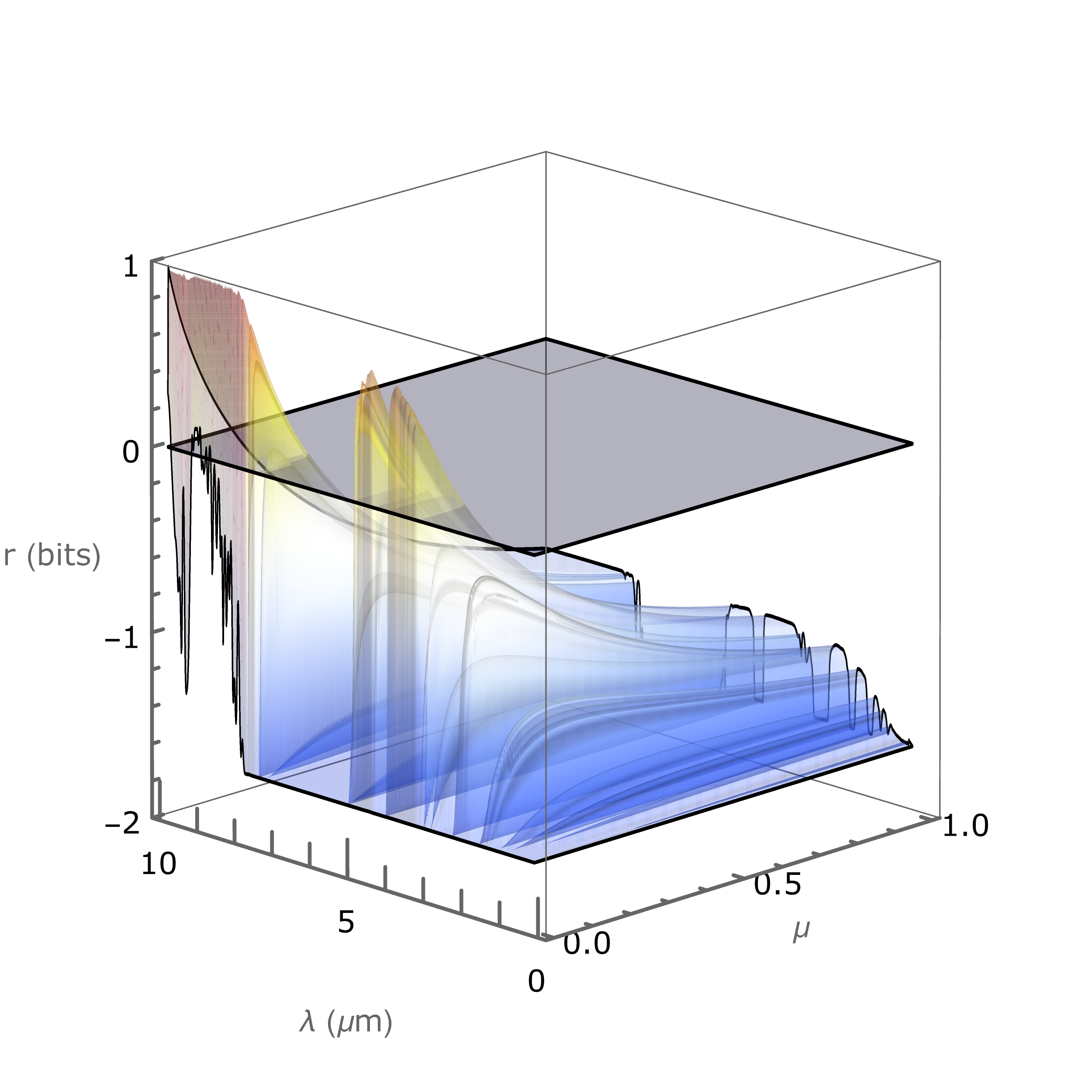}}\hspace{0.01\linewidth}
\subfloat[BBM92, cirrus 0.5~km, $\etaD=1$.]{\includegraphics[width=0.49\linewidth]{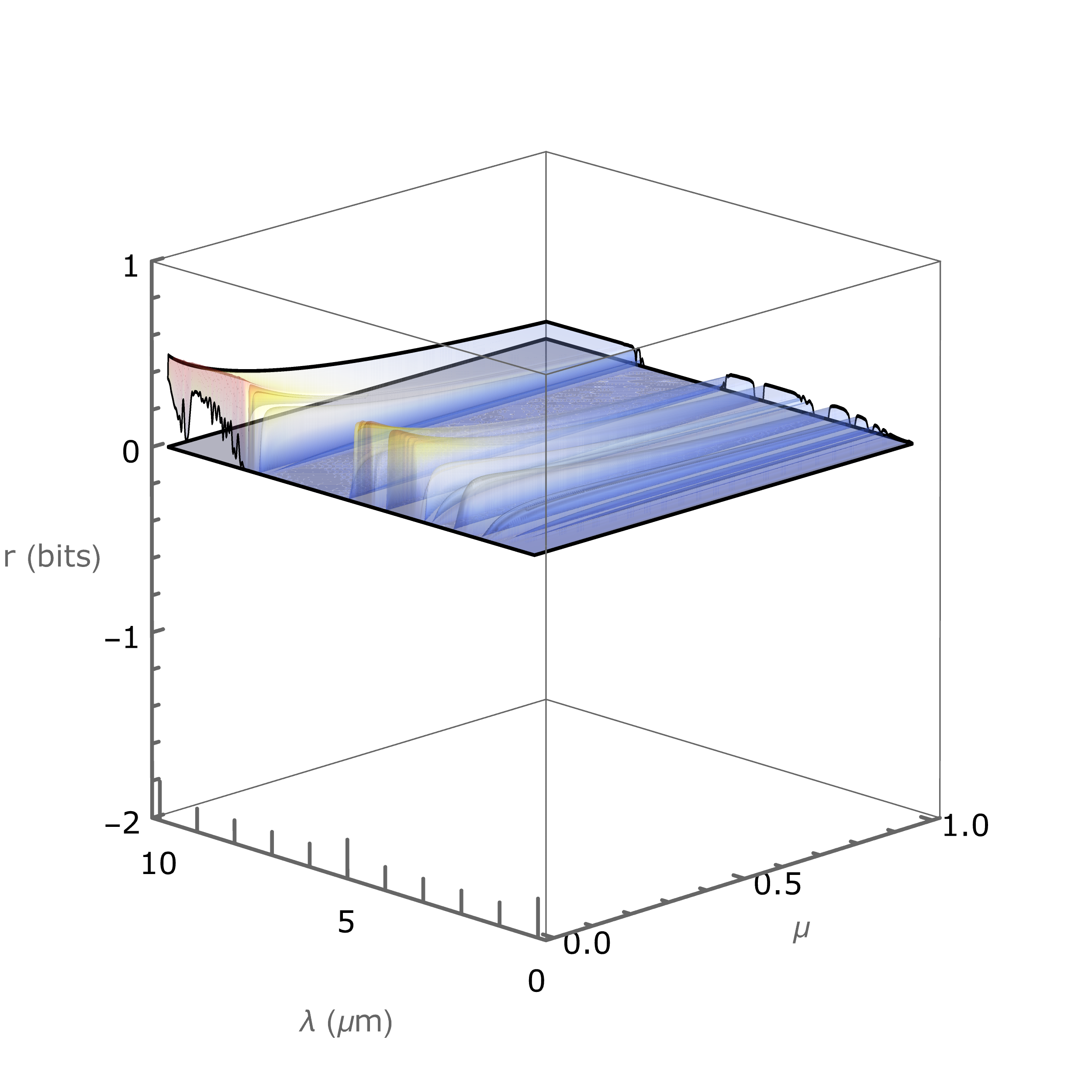}}\par\vspace{0.1em}
\subfloat[E91, stratocumulus 0.2~km, $\etaD=1$.]{\includegraphics[width=0.49\linewidth]{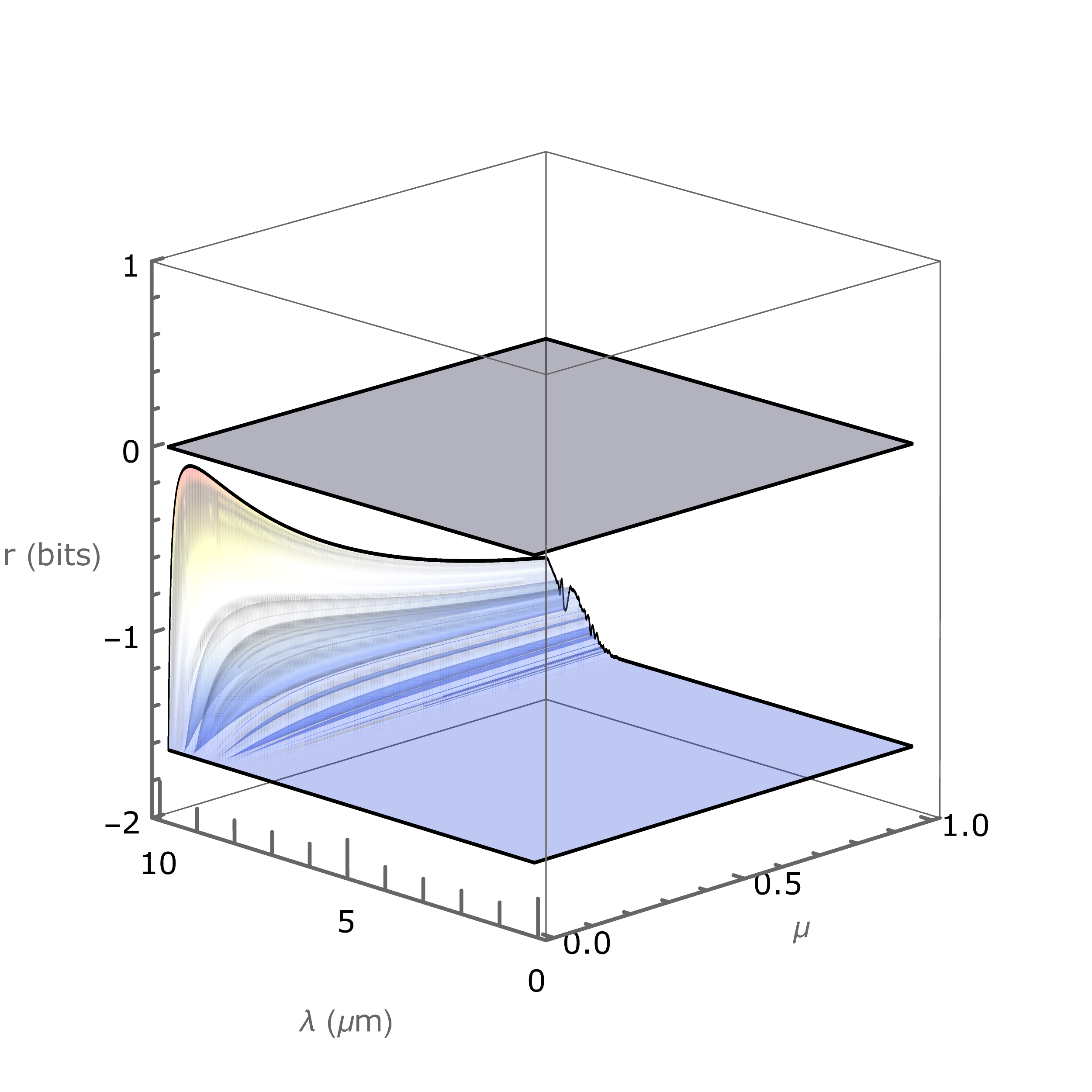}}\hspace{0.01\linewidth}
\subfloat[BBM92, stratocumulus 0.2~km, $\etaD=1$.]{\includegraphics[width=0.49\linewidth]{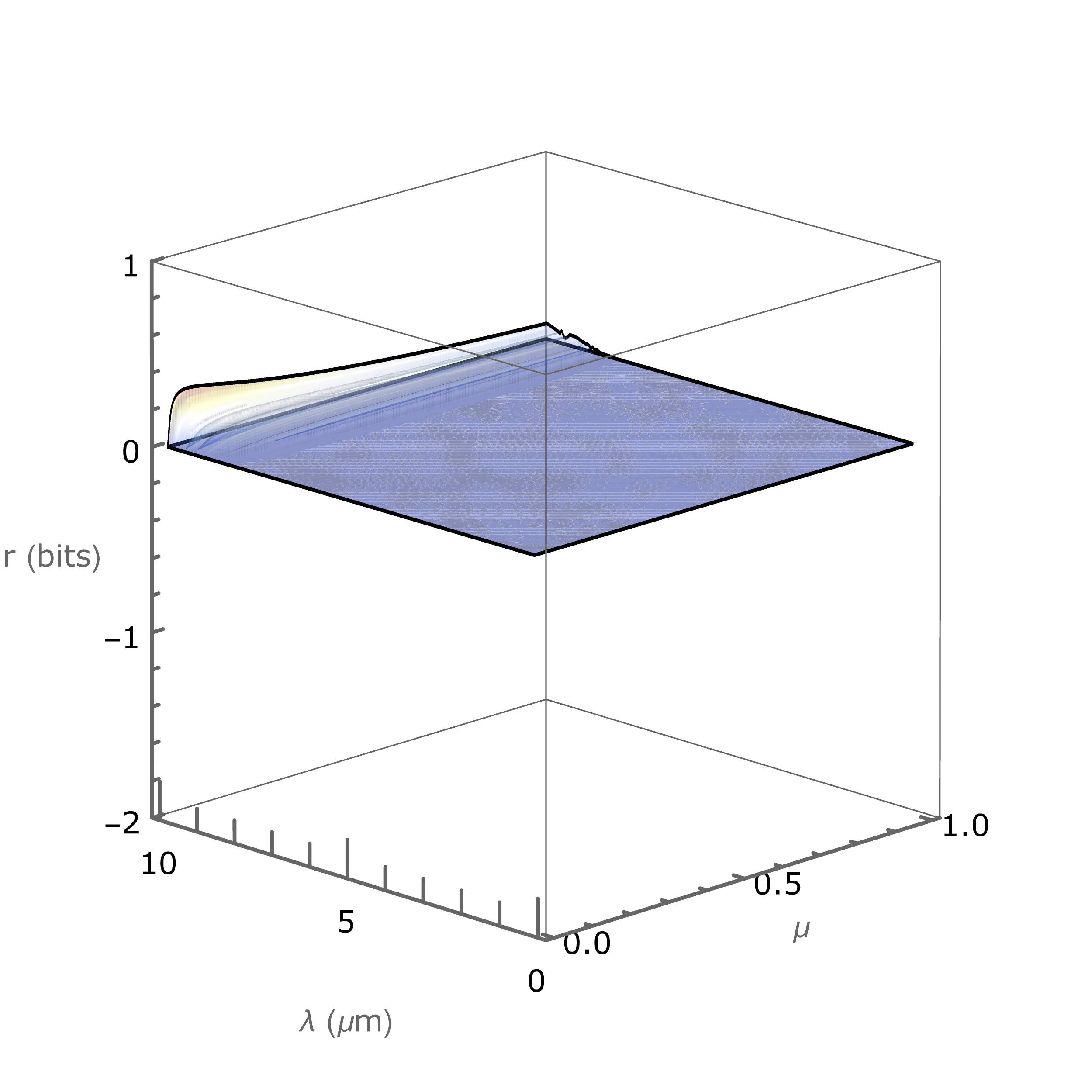}}
\end{minipage}
\caption{Entanglement-based cloud results at unit detector efficiency. Cirrus preserves positive E91 and BBM92 regions; stratocumulus leaves E91 below zero but BBM92 positive near the long-wave window.}
\label{fig:entclouds}
\end{figure*}

\begin{table*}[t]
\caption{Summary of Wavelength-Resolved Entanglement-Based Results}
\label{tab:entsummary}
\centering
\footnotesize
\begin{tabular}{@{}p{2.35cm}p{5.45cm}p{5.45cm}@{}}
\toprule
Condition & E91 & BBM92 \\
\midrule
Clear sky & Peaks at 10~$\mu$m: 0.8665, 0.9184, 0.9698, 0.9751 for $\etaD=0.138,0.25,0.8,1$; positive region typically requires $\mu\lesssim0.17$. & Peaks at 10~$\mu$m: 0.4760, 0.4854, 0.4947, 0.4956 for the same efficiencies; positive across the broad simulated domain. \\
Advective fog, 0.9~km & No positive lower bound at $\etaD=0.8$ or 1; sub-threshold rise above 8~$\mu$m. & Peaks 0.0953 and 0.1190 at $\etaD=0.8$ and 1. \\
Radiative fog, 0.9~km & Positive for $\etaD=0.1$--1; long-wave boundary near 8~$\mu$m; minimum detector efficiency for a positive lower bound: 0.02233. & Peaks 0.4310, 0.4666, 0.4874, 0.4896 for $\etaD=0.1,0.25,0.8,1$. \\
Cirrus, 0.5~km & Positive islands near 4, 5, and 8--10~$\mu$m; close to clear-sky morphology. & Broad positive region, with long-wave peak near 10~$\mu$m. \\
Stratocumulus, 0.2~km & No positive region; peak approximately $-0.05$ at $\etaD=1$. & Peaks 0.1193, 0.2671, 0.2946 at $\etaD=0.25,0.8,1$. \\
\bottomrule
\end{tabular}
\end{table*}

\section{Matched Finite-Key Protocol Results}
\label{sec:matchedresults}

\begin{figure*}[!tp]
\centering
\begin{minipage}{0.7\textwidth}
\centering
\includegraphics[width=\linewidth]{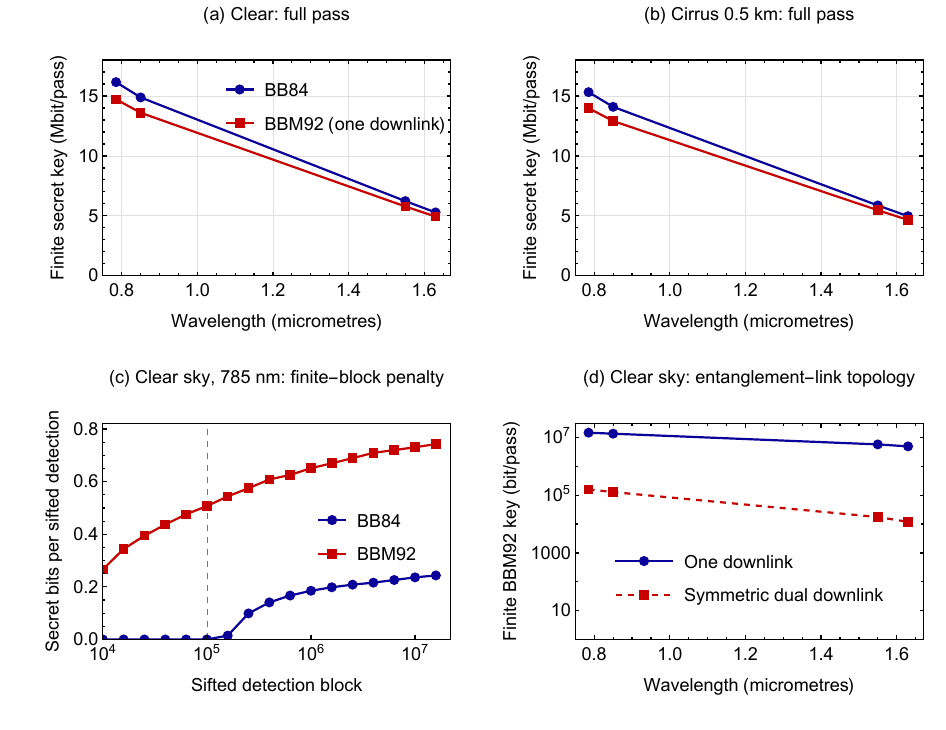}
\end{minipage}
\caption{Finite-key protocol comparisons under the matched channel and receiver model. The upper panels show the common one-downlink full-pass results under clear sky and cirrus. The lower-left panel shows the dependence of the secret fraction on the number of sifted detections at a fixed wavelength of 785~nm. The dashed vertical line marks $m=10^5$, where BB84 aborts and BBM92 remains positive. The lower-right panel compares one-downlink BBM92 with the symmetric dual-downlink architecture under clear sky.}
\label{fig:commonfinite}
\end{figure*}

Figure~\ref{fig:commonfinite} gives the directly comparable finite secret key lengths. At 785~nm, clear-sky BB84 produces $1.62\times10^7$ bit/pass and BBM92 produces $1.47\times10^7$ bit/pass. The corresponding 850-nm values are $1.49\times10^7$ and $1.36\times10^7$ bit/pass. At 1550~nm they are $6.23\times10^6$ and $5.78\times10^6$ bit/pass. Cirrus reduces the 785-nm keys to $1.53\times10^7$ and $1.40\times10^7$ bit/pass. Both finite-key protocols remain available through 1.63~$\mu$m in clear sky and cirrus for the nominal detector envelope. Their outputs fall to zero at 2.1~$\mu$m and above. Stratocumulus and both dense-fog profiles produce an abort at every candidate wavelength.

The close spacing of the full-pass curves follows from the matched one-downlink geometry and the large accumulated blocks. A second comparison fixes the number of sifted detections after basis reconciliation and retains the finite-size treatment of each protocol. At $m=10^5$ sifted detections under clear sky at 785~nm, the decoy-state BB84 calculation aborts, whereas BBM92 retains $5.07\times10^4$ secret bits. BB84 first becomes positive between $10^5$ and $3\times10^5$ sifted detections for the sampled block sizes. This fixed-sample result isolates parameter-estimation and security-proof overhead; the full-pass curves remain the relevant source-rate throughput comparison.

The choice between BB84 and BBM92 also depends on whether the satellite can be trusted. Where trusted-satellite operation is acceptable, BB84 supplies the larger throughput for the evaluated terminal. Where the spacecraft and source are excluded from the trust boundary, a dual-downlink BBM92 architecture can support source-independent ground-to-ground QKD and may be selected despite a lower nominal key rate~\cite{liao2018relay,yin2020entanglement}. In the symmetric dual-downlink benchmark, BBM92 yields $1.60\times10^5$ bit/pass at 785~nm and $1.75\times10^4$ bit/pass at 1550~nm under clear sky; the 785-nm cirrus result is $1.45\times10^5$ bit/pass. The second simultaneous channel therefore reduces the coincident block by approximately two orders of magnitude while retaining a positive finite key across the evaluated near-infrared and telecom candidates.

\begin{figure*}[!tp]
\centering
\subfloat[Weather--wavelength finite-key feasibility.]{\includegraphics[width=0.47\textwidth]{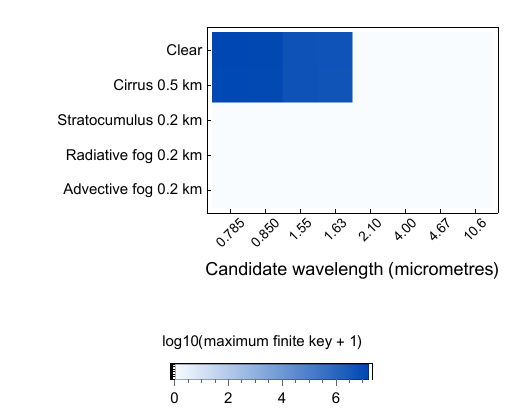}}\hfill
\subfloat[Detector--background positive-key boundary at 785~nm.]{\resizebox{0.47\textwidth}{!}{\input{Figure10b.tex}}}\par\vspace{0.25em}
\subfloat[E91 CHSH link-quality diagnostic.]{\includegraphics[width=0.47\textwidth]{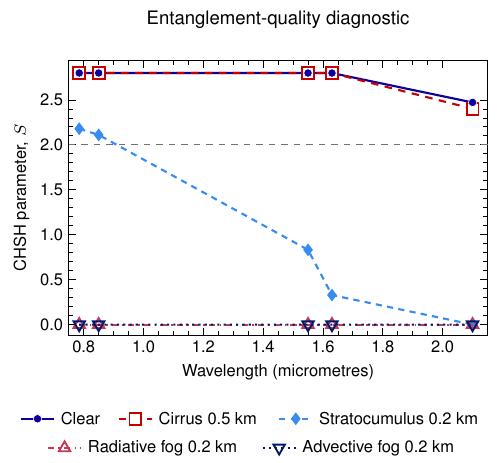}}
\caption{Operating boundaries under the matched channel and receiver model. (a) Darker blue indicates a larger finite key, taking the maximum over BB84 and one-downlink BBM92. The palest cells denote zero key for both protocols. (b) Each marker gives the largest background-count probability per gate tested for which the protocol yields a positive finite key. At 1\% detector efficiency, BB84 yields zero secret bits at all 11 background levels tested, so no BB84 marker is shown. (c) The CHSH parameter $S$ is plotted against wavelength for each weather condition. The dashed line marks the CHSH threshold $S=2$.}
\label{fig:maps}
\end{figure*}

The transmission maxima near 10--12~$\mu$m remain useful for identifying where long-wave hardware research should be concentrated. They do not provide a finite key with the nominal fixed-aperture terminal. At 10.6~$\mu$m, the wavelength-scaled diffraction penalty, $10^{-5}$ detector efficiency, thermal photon probability and finite coincident block jointly remove the channel-only advantage. The operational optimum for the evaluated hardware is therefore 785~nm in clear sky and cirrus. In Fig.~\ref{fig:maps}(a), dark blue cells indicate a positive finite key for at least one protocol. In the pale cells, both protocols abort.

The detector-background sweep in Fig.~\ref{fig:maps}(b) quantifies the margin at 785~nm. At a detector efficiency of 0.01, BB84 yields no secret key at any of the background levels tested, whereas BBM92 yields a positive key up to a background-count probability of $10^{-6}$ per gate. At a detector efficiency of 0.10, the corresponding limits are approximately $3.2\times10^{-6}$ for BB84 and $3.2\times10^{-5}$ for BBM92. At unit efficiency both protocols remain positive throughout the simulated $10^{-9}$--$10^{-4}$ range. These limits allow the network scheduler to account for detector efficiency and background counts. They also show why a positive asymptotic fraction alone is insufficient for a pass decision.

The matched E91 calculation is used as a link-quality check. Figure~\ref{fig:maps}(c) shows a modelled CHSH violation, $S>2$, at 785 and 850~nm in clear sky and cirrus. Stratocumulus retains only a narrow submicrometre violation in the diagnostic, while dense fog gives none. These values agree with the broader E91 parameter-space results on the location and fragility of positive regions. E91 remains outside the finite-key protocol ranking because Eq.~\eqref{eq:e91} is asymptotic.

\section{Joint Wavelength--Protocol Operating Map}
\label{sec:policy}

The controller first excludes links that cannot operate under the prevailing weather conditions and then chooses among hardware-supported wavelength--protocol pairs. Let $p\in\{\mathrm{BB84},\mathrm{BBM92}\}$ denote the candidate protocol and let $\Lambda_{\mathrm{hw}}^{p}$ denote the wavelengths supported by the corresponding source, filters, optics, and detector. Using the number of secret bits per pass, we define the following link-level decision rule:
\begin{equation}
 (p^{\star},\lambda^{\star})=\arg\max_{p,\lambda\in\Lambda_{\mathrm{hw}}^{p}}
 \left[\ell_p\!\left(\lambda,w,t;\boldsymbol{\theta}_p\right)-C_{\mathrm{sw}}(p,\lambda)\right],
 \label{eq:policy}
\end{equation}
subject to $\ell_p>0$ and $p\in\mathcal{P}_{\mathrm{trust}}$. Here $(p^{\star},\lambda^{\star})$ is the protocol and wavelength pair that maximises the net key length. The quantity $\ell_p$ is the predicted secret key length per pass for protocol $p$ at wavelength $\lambda$, weather state $w$ and pass time $t$. The set $\mathcal{P}_{\mathrm{trust}}$ contains the protocols permitted by the mission trust policy. The term $C_{\mathrm{sw}}$ represents an optional switching or service-priority cost in equivalent key bits. The parameter vector $\boldsymbol{\theta}_p$ contains the detector response, source brightness, timing, background, apertures and security settings. Conventional trusted-relay BB84 is removed from this set when the spacecraft lies outside the permitted trust boundary. Dual-downlink BBM92 can then remain eligible once its two-link finite-key and simultaneous-visibility requirements are satisfied. E91 supplies an independent CHSH-quality flag to the controller; it does not enter Eq.~\eqref{eq:policy} until a matched composable finite-key treatment is specified.

\begin{table*}[t]
\caption{Weather-Conditioned Link-Level Operating Guidance}
\label{tab:policy}
\centering
\footnotesize
\begin{tabular}{@{}p{2.25cm}p{3.45cm}p{3.45cm}p{4.55cm}@{}}
\toprule
Weather state & Broad screening result & Matched finite-key result & Controller action \\
\midrule
Clear / optically thin & Multiple atmospheric windows; E91 and BBM92 positive over broad parameter regions. & 785~nm gives $1.62\times10^7$ BB84 and $1.47\times10^7$ BBM92 bit/pass. & Use the installed certified near-infrared band; choose the protocol from finite key, service type and switching cost. \\
Cirrus / cirrus-thin & Strong 1.63-$\mu$m BB84 window and positive entanglement regions. & 785~nm gives $1.53\times10^7$ BB84 and $1.40\times10^7$ BBM92 bit/pass for 0.5-km cirrus. & Retain the near-infrared link and avoid unnecessary band switching. \\
Radiative fog & Channel-only BB84 and entanglement models show a 10--12-$\mu$m opportunity. & The 0.2-km profile aborts for both protocols with the nominal terminal. & Hand over or defer; retain the long-wave case as a hardware-development target. \\
Advective fog & A narrow BB84 solution appears near 867~nm at 0.775-km visibility; asymptotic E91 remains infeasible at 0.9~km. & The 0.2-km profile aborts at every candidate wavelength. & Initiate handover or postponement. \\
Thin stratus / stratocumulus & Channel-only models retain a narrow 11.1-$\mu$m feature; asymptotic BBM92 is more tolerant than E91. & The 0.2-km stratocumulus profile aborts for both finite-key protocols. & Declare no link for the nominal terminal; evaluate long-wave operation in a dedicated hardware study. \\
Dense low/middle cloud & No positive screening key in the evaluated cases. & No candidate enters the finite-key operating set. & Route through another optical ground station or a stored-key path. \\
\bottomrule
\end{tabular}
\end{table*}

The map supplies a weather-conditioned link state to a network scheduler. A constellation controller can use forecast and nowcast data to reserve a ground station, select a wavelength-capable terminal and choose an entanglement service before acquisition. Dense cloud and the evaluated dense-fog states become erasures that trigger spatial diversity. The long-wave transmission window in radiative fog remains of interest for future terminal designs, although neither protocol yields a finite key with the present terminal. This interface provides a direct route from wavelength-resolved link modelling to weather-aware resource allocation in a satellite quantum network.

\FloatBarrier
\section{Outlook}
\label{sec:outlook}

Building on this study, the next stage is an experimentally calibrated wavelength--protocol controller. The present finite-key framework places BB84 and BBM92 on a common secret-bit/pass basis, while E91 provides a CHSH-conditioned measure of entanglement quality. A dedicated composable finite-key treatment of E91, incorporating detection-efficiency, locality and random-setting requirements, would bring all three protocols within a common operational framework.

The matched BBM92 model includes intrinsic polarisation error, dark counts, afterpulsing, thermal background, filter bandwidth, field of view and coincidence timing. Measured source statistics and detector transfer functions could be used to resolve multipair emission, detector saturation, timing jitter and basis-dependent efficiencies directly, replacing the present 1\% aggregate intrinsic-error allowance. The symmetric dual-downlink benchmark can likewise be extended to separated ground stations using site-specific time-dependent channels, simultaneous visibility and orbit-dependent co-visibility. This would quantify source-independent ground-to-ground operation within the trusted-receiver security model of BBM92.

Further improvements could be obtained by optimising the terminal design and accounting for atmospheric propagation effects. The detector-efficiency envelope and Fig.~\ref{fig:maps}(b) define a first-order sensitivity analysis into which measured source brightness, detector response, filter loss and telescope size can be substituted. A complete terminal study can then incorporate turbulence, scintillation, beam wander, pointing loss and adaptive-optics performance alongside fixed-aperture diffraction, allowing the relative merits of 785 and 1550~nm to be reassessed for specific terminal designs.

The deterministic MODTRAN classes used here provide controlled weather comparisons. The matched 0.2-km fog profiles also establish a common reference, while site-calibrated radiance and transmission can replace the inverse-visibility scaling used in the simulations at 0.9-km visibility. Field validation can combine these data with co-located spectroradiometer or lidar, visibility, liquid-water path, cloud-base and cloud-class measurements. Local weather occurrence distributions, orbit-by-orbit access and alternative optical ground stations would then convert the conditional link utility into annual secure-key yield and outage probability.

Together with recent progress in sources, entanglement, upconversion and free-space QKD at 2.1--4~$\mu$m~\cite{prabhakar2020two,dada2021near,li2025twocolour,delazzari2026midinfrared}, the atmospheric windows near 10--12~$\mu$m define a focused programme for long-wave sources, detectors, apertures and background rejection. Their system-level benefit can be assessed directly against geographic ground-station diversity.

\section{Conclusion}
\label{sec:conclusion}
We have combined weather-dependent atmospheric transmission with wavelength-resolved BB84, E91 and BBM92 models and a matched finite-key comparison of BB84 and BBM92. We use the atmospheric and entanglement calculations to identify candidate wavelengths. The common terminal model then determines which regions provide finite secret bit/pass. For clear sky, the nominal 785-nm terminal produces $1.62\times10^7$ BB84 and $1.47\times10^7$ BBM92 bit/pass. The corresponding 0.5-km cirrus values are $1.53\times10^7$ and $1.40\times10^7$ bit/pass. At a fixed block of $10^5$ sifted detections, BB84 aborts while BBM92 retains $5.07\times10^4$ secret bits, exposing a finite-size regime that is hidden by the full-pass totals. Dense fog and low liquid-water cloud trigger an abort for both protocols.

Atmospheric screening identifies windows near 10--12~$\mu$m. The simulations in these windows reveal the dependence of E91 and BBM92 performance on source brightness and detector efficiency. The matched finite-key calculation shows that fixed-aperture diffraction, detector response, thermal background and finite block size prevent those windows from entering the nominal operational set. We use E91 as a CHSH-conditioned quality check, with Bell violation retained at the favourable near-infrared points. Where the satellite must remain untrusted, dual-downlink BBM92 offers an alternative to trusted-relay BB84. The symmetric two-channel benchmark retains $1.60\times10^5$ BBM92 bit/pass at 785~nm under clear sky and quantifies the reduction in secret key length when both photons are transmitted to the ground. The resulting controller classifies the weather, removes aborting links, compares BB84 and BBM92 in finite key bits, applies the trust-policy constraint, and initiates ground-station handover or postponement when no certified pair remains.

\section*{Data availability}
The data supporting the findings of this study are available from the authors upon reasonable request.

\section*{Acknowledgment}
A. C. Dada acknowledges support from the Royal Society (Grant No.~RG$\backslash$R1$\backslash$251474).

\bibliographystyle{IEEEtran}
\bibliography{references}

\end{document}

%% file: Figure10b.tex
\begin{tikzpicture}
\begin{loglogaxis}[
  scale only axis,width=201pt,height=125pt,
  font=\sffamily\footnotesize,
  title={Clear sky, 785 nm: positive-key boundary},
  title style={font=\sffamily\small,yshift=6pt},
  xlabel={Detector efficiency},
  ylabel={Maximum background-count probability per gate},
  xmin=0.0085,xmax=1.18,ymin=6e-10,ymax=1.65e-4,
  xtick={0.01,0.05,0.10,0.50,1},
  xticklabels={0.01,0.05,0.10,0.50,1},
  ytick={1e-9,1e-8,1e-7,1e-6,1e-5,1e-4},
  yticklabels={$10^{-9}$,$10^{-8}$,$10^{-7}$,$10^{-6}$,$10^{-5}$,$10^{-4}$},
  tick align=inside,axis line style={black},tick style={black},
  grid=major,major grid style={black!12,line width=0.25pt},
  legend style={at={(0.95,0.065)},anchor=south east,draw=none,
    fill=none,font=\sffamily\footnotesize,cells={anchor=west},row sep=2pt}
]
\addplot[bbblue,line width=1pt,mark=*,mark size=1.9pt] coordinates {
  (0.01778279410038923,3.162277660168379e-7)
  (0.03162277660168379,1e-6)
  (0.05623413251903491,3.162277660168379e-6)
  (0.1,3.162277660168379e-6)
  (0.1778279410038923,1e-5)
  (0.31622776601683794,1e-5)
  (0.5623413251903491,3.1622776601683795e-5)
  (1,1e-4)
};
\addlegendentry{BB84}
\addplot[bbred,line width=1pt,mark=square,mark size=2.6pt,
  mark options={line width=0.9pt}] coordinates {
  (0.01,1e-6)
  (0.01778279410038923,3.162277660168379e-6)
  (0.03162277660168379,3.162277660168379e-6)
  (0.05623413251903491,1e-5)
  (0.1,3.1622776601683795e-5)
  (0.1778279410038923,3.1622776601683795e-5)
  (0.31622776601683794,1e-4)
  (0.5623413251903491,1e-4)
  (1,1e-4)
};
\addlegendentry{BBM92}
\end{loglogaxis}
\end{tikzpicture}